\documentclass[pdflatex,sn-nature]{sn-jnl}

\usepackage[T1]{fontenc}
\usepackage{lmodern}
\usepackage{xcolor}
\usepackage{amsmath,amssymb}
\usepackage{graphicx,array,longtable,booktabs,calc}
\setcitestyle{super}

\hypersetup{hidelinks}
\begin{document}
\title[Revisiting delta-learning]{Revisiting delta-learning for reliable adaptation of universal interatomic potentials}

\author*[1]{\fnm{Wenwen} \sur{Li}}\email{wenwenli@preferred.jp}
\author[1]{\fnm{Nontawat} \sur{Charoenphakdee}}
\author[1]{\fnm{Yuta} \sur{Tsuboi}}
\author[1]{\fnm{So} \sur{Takamoto}}

\affil*[1]{\orgname{Preferred Networks}, \orgaddress{\city{Tokyo}, \country{Japan}}}

\abstract{Adapting universal machine-learned interatomic potentials requires both accurate predictions and reliable behavior in atomistic simulations. Here we revisit delta-learning as a simple adaptation strategy, adding an independent, lightweight moment tensor correction to a frozen pretrained MACE potential. We compare this approach with five fine-tuning strategies through benchmarks spanning the thermodynamic and transport properties of liquid water, defect and dislocation behavior in tungsten, and equations of state and phase transitions in silica. Delta-learning achieves competitive accuracy across these diverse applications. Both delta-learning and replay-based fine-tuning successfully complete all tested calculations, whereas the other strategies exhibit instabilities or convergence difficulties in some simulation settings despite improved held-out prediction errors. Analysis of failure pathways further shows that delta-learning can retain the base model's physically reasonable energy response beyond the adaptation data. These results establish lightweight delta-learning as a strong practical baseline that combines predictive accuracy with simulation reliability without requiring pretraining-data replay. They also demonstrate the importance of evaluating adapted potentials through application-level properties and simulation outcomes, alongside held-out errors.}
\maketitle

Universal machine-learned interatomic potentials (uMLIPs), including the MACE-MP family \cite{ref01,ref02}, CHGNet \cite{ref03}, and subsequent models \cite{ref04,ref05}, provide broadly applicable energy and force predictions without system-specific training. Their accuracy, however, remains limited by the coverage and fidelity of their reference data. Limited coverage can compromise predictions for defects and dislocations \cite{ref06,ref07}, while approximations in the reference electronic-structure method can affect liquid properties and polymorph energetics \cite{ref08,ref42,ref43}. Application-specific adaptation is therefore often needed to achieve the accuracy required for the observable of interest.

Fine-tuning is a widely used route for adapting uMLIPs, in which the pretrained model's weights are updated using application-specific reference data \cite{ref11,ref12}. This can involve updating all parameters or freezing selected layers while optimizing the remaining weights. Other strategies, such as replay, incorporate pretraining data alongside the target data to help retain previously learned behavior \cite{ref11}. These approaches seek to use the knowledge encoded in the pretrained model while adjusting its predictions to the target application.

An alternative is \ensuremath{\Delta}-learning, which keeps the pretrained potential fixed and trains an additional model to predict the difference between its predictions and the target reference data \cite{ref16}. Adaptation is thus achieved through an additive correction, without updating the pretrained model's weights or requiring pretraining-data replay. Despite its conceptual simplicity, \ensuremath{\Delta}-learning remains less extensively explored than fine-tuning for adapting universal interatomic potentials \cite{ref11,ref12,ref31}. This motivates revisiting its potential as a practical route to accurate and reliable atomistic simulations.

Several fine-tuning strategies have been developed for adapting universal interatomic potentials, including partial layer freezing, pretraining-data replay, and regularization toward pretrained weights, with demonstrated benefits for predictive accuracy and data efficiency \cite{ref11,ref12,ref13}. Grandel et al. compared fine-tuning strategies across multiple materials, examining phonons, thermodynamic and elastic properties, and potential-energy surfaces associated with phase transitions, thereby extending the physical validation of these approaches \cite{ref54}. In a direct comparison of fine-tuning and \ensuremath{\Delta}-learning, Radova et al. found that frozen transfer learning achieved higher predictive accuracy than the small residual models tested on Cu--H \cite{ref12}. These studies provide valuable guidance for selecting adaptation methods, while also showing that comparative conclusions must be interpreted in the context of the models, target systems, and evaluation criteria considered.

Whether rankings based on predictive accuracy also hold in practical simulations remains to be established. Low held-out errors do not by themselves demonstrate that an adapted model will sustain stable dynamics or converge reliably in structural and transition-path optimization. Previous work has also found that layer freezing and replay do not always prevent forgetting under particular adaptation conditions \cite{ref14}. These observations motivate direct comparisons of \ensuremath{\Delta}-learning and multiple fine-tuning strategies using common target-data splits and simulation protocols, with both property accuracy and calculation reliability assessed. A central question is whether an independent, lightweight residual correction can meet both requirements across different materials and simulation tasks without pretraining-data replay. This question motivates our reassessment of \ensuremath{\Delta}-learning.

Here, we use a lightweight moment tensor potential (MTP) as an independent correction model to learn the difference between target reference data and the predictions of a frozen pretrained MACE potential. We compare this \ensuremath{\Delta}-learning approach with five fine-tuning strategies: updating all parameters (Full), updating selected network layers (Half), updating only the readouts (Head), incorporating pretraining-data replay (Replay), and regularizing parameter deviations from pretrained weights (L2-SP). The Results first compare held-out energy, force and stress accuracy, then examine the thermodynamic and transport properties of liquid water, defect and dislocation behavior in tungsten, and equations of state and phase transitions in silica, assessing both predictive accuracy and the stability and convergence of practical calculations. Finally, we examine cases of simulation instability using energy responses and patterns of parameter changes to investigate why some fine-tuning strategies become unstable.

\section{Results}\label{results}

\subsection{Benchmark systems and adaptation strategies}\label{benchmark-systems-and-adaptation-strategies}

We benchmark liquid water, tungsten, and silica through their thermodynamic and transport properties, defect and dislocation behavior, and equations of state and phase transitions, respectively. Together, these systems span hydrogen-bonded liquids, metals, and covalent network materials, as well as dynamics, structural optimization, and phase-transition calculations. Adaptation data are drawn from published MB-pol water datasets \cite{ref09a,ref09b,ref09c,ref10}, PBE datasets for tungsten defects and dislocations \cite{ref17,ref18}, and a SCAN silica dataset \cite{ref08} (Table~\ref{tab:1}).

\begin{figure}[!tbp]
\centering
\includegraphics[width=\linewidth,height=.72\textheight,keepaspectratio]{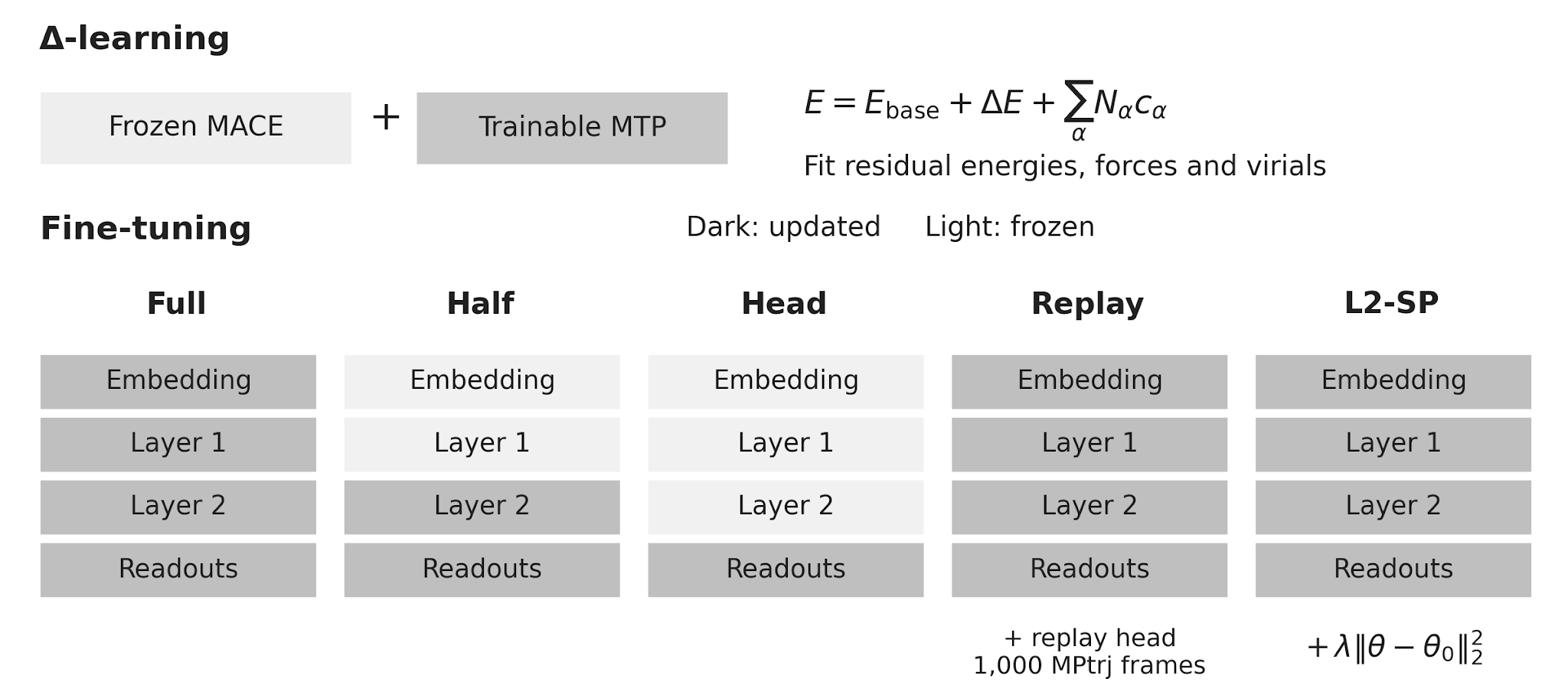}
\caption{\textbf{$\Delta$-learning and fine-tuning strategies.}
$\Delta$-learning adds an MTP correction to a frozen MACE potential,
with composition-dependent energy alignment.
Fine-tuning updates the dark-shaded network blocks.
Each interaction layer includes its product block.
Replay adds a source-data head, and L2-SP anchors weights to their
pretrained values. Hyperparameter grids are listed in Table~1.}
\label{fig:1}
\end{figure}

We compare the MTP-based \ensuremath{\Delta}-model with five fine-tuning strategies, denoted FT-full, FT-half, FT-head, FT-replay, and FT-L2SP (Fig.~\ref{fig:1}; Table~\ref{tab:1}). All routes share the same application-specific training and hold-out splits; FT-replay additionally uses 1,000 pretraining configurations. For FT-L2SP, regularization coefficients are calibrated against the parameter displacement and task loss of a converged Full model, and multiple constraint strengths are tested. Definitions of the adaptation strategies and training procedures are given in Methods.

The benchmark comprises 44 adapted models: 18 for water, 13 for tungsten, and 13 for silica. Multiple models within a strategy correspond to different learning rates or, for FT-L2SP, regularization coefficients. Table~\ref{tab:1} summarizes the model configurations and hyperparameter grids, with model-level details in Supplementary Tables S1--S3. We evaluate held-out energy, force and stress errors, physical properties, and the stability and convergence of practical calculations (Fig.~\ref{fig:2} and Table~\ref{tab:2}).

\begin{table}[!tbp]
\small\setlength{\tabcolsep}{3pt}\renewcommand{\arraystretch}{1.17}
\caption[\textbf{Training background and model configurations.}]{\textbf{Training background and model configurations.} (A) Pretrained models, pretraining corpora and target datasets; counts refer to atomic configurations. (B) Trainable components and learning-rate grids. Each listed learning rate is evaluated; L2-SP crosses these rates with the penalty coefficients below. The pretrained models are used as distributed \cite{ref01,ref02}. MPTrj denotes Materials Project trajectories; sAlex is a subsampled Alexandria dataset. W combines radiation-damage and dislocation datasets: training counts are 3,186 + 85 and hold-out counts 563 + 15. Replay additionally uses 1,000 MPTrj configurations. L2-SP uses \ensuremath{\lambda} = \{3\ensuremath{\times}10\textsuperscript{\ensuremath{-}7}, 3\ensuremath{\times}10\textsuperscript{\ensuremath{-}6}, 3\ensuremath{\times}10\textsuperscript{\ensuremath{-}5}\} for water, \{10\textsuperscript{\ensuremath{-}5}, 10\textsuperscript{\ensuremath{-}3}\} for W and \{3\ensuremath{\times}10\textsuperscript{\ensuremath{-}7}, 3\ensuremath{\times}10\textsuperscript{\ensuremath{-}5}\} for SiO\textsubscript{2}. Further training details are given in Methods.}\label{tab:1}
\begin{tabular}{@{}
  >{\raggedright\arraybackslash}p{(\columnwidth - 8\tabcolsep) * \real{0.1368}}
  >{\raggedright\arraybackslash}p{(\columnwidth - 8\tabcolsep) * \real{0.2350}}
  >{\raggedright\arraybackslash}p{(\columnwidth - 8\tabcolsep) * \real{0.2179}}
  >{\raggedright\arraybackslash}p{(\columnwidth - 8\tabcolsep) * \real{0.2051}}
  >{\raggedright\arraybackslash}p{(\columnwidth - 8\tabcolsep) * \real{0.2051}}@{}}
\toprule
\multicolumn{5}{@{}l@{}}{\textbf{A \textbar{} Pretrained models and target datasets}} \\
\multicolumn{2}{@{}>{\raggedright\arraybackslash}p{(\columnwidth - 8\tabcolsep) * \real{0.3718} + 2\tabcolsep}}{} & \textbf{Water} & \textbf{W} & \textbf{SiO\textsubscript{2}} \\
\midrule
\multicolumn{2}{@{}>{\raggedright\arraybackslash}p{(\columnwidth - 8\tabcolsep) * \real{0.3718} + 2\tabcolsep}}{Pretrained model} & MACE-MPA-0 medium & MACE-MP-0 medium & MACE-MPA-0 medium \\
\multicolumn{2}{@{}>{\raggedright\arraybackslash}p{(\columnwidth - 8\tabcolsep) * \real{0.3718} + 2\tabcolsep}}{Pretraining data} & MPTrj + sAlex & MPTrj & MPTrj + sAlex \\
\multicolumn{2}{@{}>{\raggedright\arraybackslash}p{(\columnwidth - 8\tabcolsep) * \real{0.3718} + 2\tabcolsep}}{Adaptation reference} & MB-pol \cite{ref10} & DFT-PBE \cite{ref17,ref18} & DFT-SCAN \cite{ref08} \\
\multicolumn{2}{@{}>{\raggedright\arraybackslash}p{(\columnwidth - 8\tabcolsep) * \real{0.3718} + 2\tabcolsep}}{Training frames} & 115 & 3,271 & 2,613 \\
\multicolumn{2}{@{}>{\raggedright\arraybackslash}p{(\columnwidth - 8\tabcolsep) * \real{0.3718} + 2\tabcolsep}}{Hold-out frames} & 28 & 578 & 461 \\
\midrule
\multicolumn{5}{@{}l@{}}{\textbf{B \textbar{} Trainable components and learning-rate grids}} \\
 & \textbf{Updated component} & \textbf{Water \ensuremath{\eta}} & \textbf{W \ensuremath{\eta}} & \textbf{SiO\textsubscript{2} \ensuremath{\eta}} \\
\ensuremath{\Delta} & MTP correction; base frozen & --- & --- & --- \\
Full & All parameters & 10\textsuperscript{\ensuremath{-}5}, 10\textsuperscript{\ensuremath{-}4}, 10\textsuperscript{\ensuremath{-}3} & 10\textsuperscript{\ensuremath{-}4}, 10\textsuperscript{\ensuremath{-}3} & 10\textsuperscript{\ensuremath{-}4}, 10\textsuperscript{\ensuremath{-}3} \\
Half & Last layer + readouts & 10\textsuperscript{\ensuremath{-}4}, 10\textsuperscript{\ensuremath{-}3} & 10\textsuperscript{\ensuremath{-}4}, 10\textsuperscript{\ensuremath{-}3} & 10\textsuperscript{\ensuremath{-}4}, 10\textsuperscript{\ensuremath{-}3} \\
Head & Readouts only & 10\textsuperscript{\ensuremath{-}4}, 10\textsuperscript{\ensuremath{-}3}, 10\textsuperscript{\ensuremath{-}2} & 10\textsuperscript{\ensuremath{-}3}, 10\textsuperscript{\ensuremath{-}2} & 10\textsuperscript{\ensuremath{-}3}, 10\textsuperscript{\ensuremath{-}2} \\
Replay & All + replay head & 10\textsuperscript{\ensuremath{-}5}, 10\textsuperscript{\ensuremath{-}4}, 10\textsuperscript{\ensuremath{-}3} & 10\textsuperscript{\ensuremath{-}4}, 10\textsuperscript{\ensuremath{-}3} & 10\textsuperscript{\ensuremath{-}4}, 10\textsuperscript{\ensuremath{-}3} \\
L2-SP & All; with weight penalty \ensuremath{\lambda} & 10\textsuperscript{\ensuremath{-}4}, 10\textsuperscript{\ensuremath{-}3}\newline{} (\ensuremath{\lambda}: 3\ensuremath{\times}10\textsuperscript{\ensuremath{-}7} / 3\ensuremath{\times}10\textsuperscript{\ensuremath{-}6} / 3\ensuremath{\times}10\textsuperscript{\ensuremath{-}5} ) & 10\textsuperscript{\ensuremath{-}4}, 10\textsuperscript{\ensuremath{-}3}\newline{} (\ensuremath{\lambda}: 10\textsuperscript{\ensuremath{-}5} / 10\textsuperscript{\ensuremath{-}3} ) & 10\textsuperscript{\ensuremath{-}4}, 10\textsuperscript{\ensuremath{-}3}\newline{} (\ensuremath{\lambda}: 3\ensuremath{\times}10\textsuperscript{\ensuremath{-}7} / 3\ensuremath{\times}10\textsuperscript{\ensuremath{-}5} ) \\
\multicolumn{2}{@{}>{\raggedright\arraybackslash}p{(\columnwidth - 8\tabcolsep) * \real{0.3718} + 2\tabcolsep}}{Number of adapted models} & 18 & 13 & 13 \\
\botrule
\end{tabular}
\end{table}

\subsection{Held-out energy, force, and stress accuracy}\label{held-out-energy-force-and-stress-accuracy}

\begin{figure}[!tbp]
\centering
\includegraphics[width=\linewidth,height=.72\textheight,keepaspectratio]{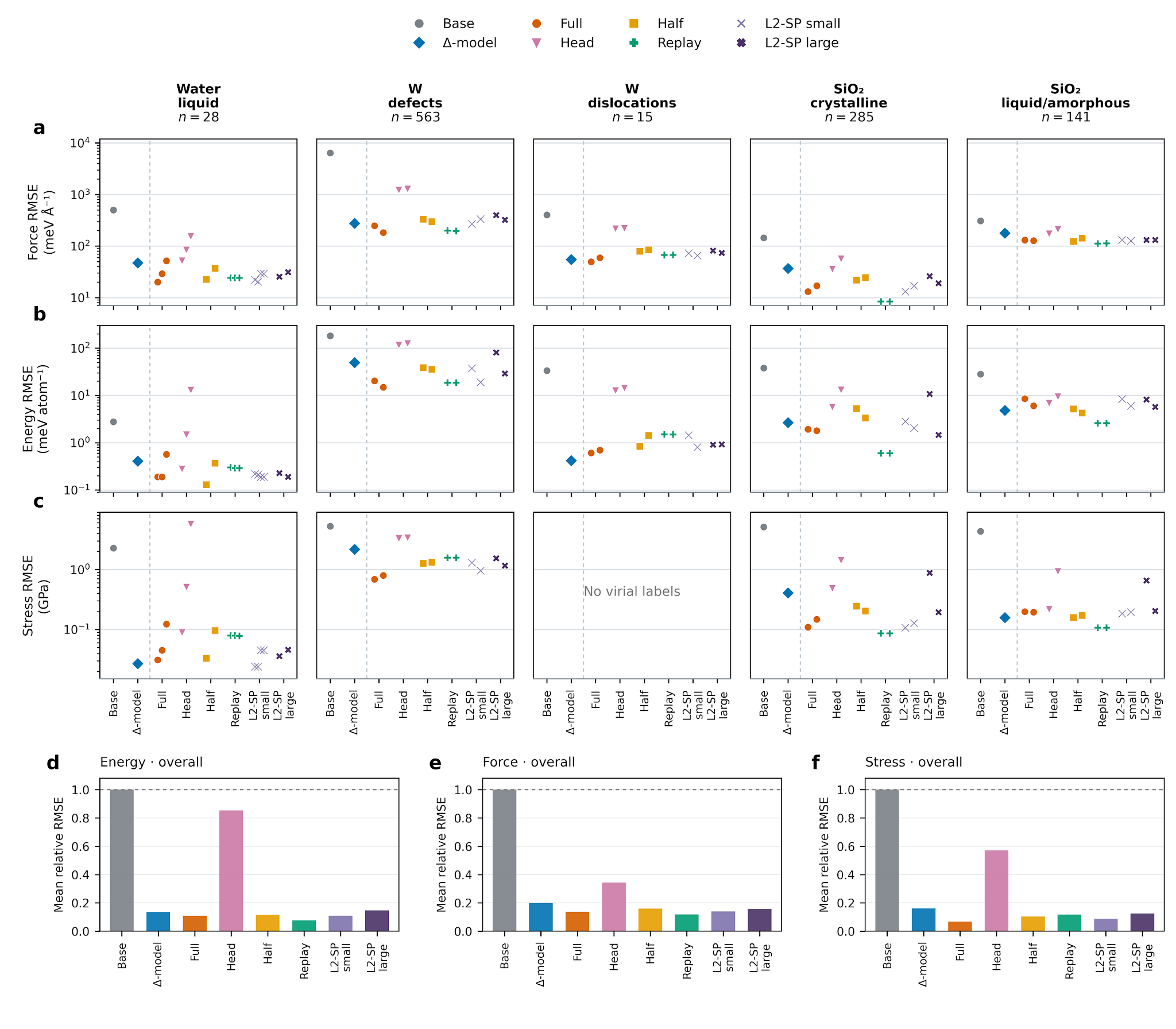}
\caption[\textbf{Held-out prediction errors and overall accuracy across adaptation strategies.}]{\textbf{Held-out prediction errors and overall accuracy across adaptation strategies.} a--c, Force, energy and stress RMSEs for five evaluation subsets; energy errors are per atom after removal of a constant energy offset. Colors and markers identify the methods consistently across Figures 2, 4 and 5: Base, grey circles; \ensuremath{\Delta}-model, blue diamonds; Full, orange circles; Head, pink downward triangles; Half, gold squares; Replay, green filled pluses; L2-SP small, light-purple crosses; and L2-SP large, dark-purple filled crosses. Horizontal offsets separate settings within each method. L2-SP large uses the largest \ensuremath{\lambda} tested for each material; L2-SP small pools the remaining \ensuremath{\lambda} values. d--f, Overall energy, force and stress errors, respectively. Each RMSE is normalized by the corresponding base-model error, averaged over settings within each method, then equally over subsets within each material, and finally equally over water, tungsten and silica. Bars show these equal-material means; the dashed line denotes the base-model value of 1. Lower values indicate smaller errors. None of the 15 tungsten dislocation frames has a virial label, so stress cannot be evaluated for this subset; the tungsten stress contribution uses defects only. Panels a--c use logarithmic axes and d--f use linear axes. Settings are hyperparameter variations, not independent statistical replicates. Model-level values are listed in Supplementary Tables S1--S3.}
\label{fig:2}
\end{figure}

Adaptation substantially reduces held-out prediction errors across the benchmark, although the magnitude of improvement varies with the material, property, and hyperparameter setting (Fig.~\ref{fig:2}a--c). Most adapted models improve energy, force, and stress predictions relative to the base potentials, while some FT-head settings retain large errors or exceed the base-model error. Force-error reductions are smaller for disordered silica than for the other evaluation subsets. Figure~\ref{fig:2} shows all tested settings rather than only the best-performing model from each method.

The overall errors reveal clear differences between adaptation strategies (Fig.~\ref{fig:2}d--f). We average the normalized errors for water, tungsten, and silica, giving each material the same weight. All methods except FT-head reduce the mean normalized energy, force, and stress RMSEs to approximately 20\% of the corresponding base-model values or less. FT-replay achieves the lowest overall energy and force errors, while FT-full gives the lowest stress error. The \ensuremath{\Delta}-model reduces these three errors to 13.7\%, 20.0\%, and 16.1\% of the base-model values, respectively, but remains less accurate overall than Full and Replay. These differences are consistent with restrictions on adaptation flexibility: FT-head updates only the readouts, while a larger L2-SP coefficient more strongly penalizes deviations from the pretrained weights. The lightweight MTP correction likewise has limited model capacity, which may contribute to the \ensuremath{\Delta}-model's higher held-out errors relative to Full and Replay.

\ensuremath{\Delta}-learning substantially reduces prediction errors, although Full and Replay achieve lower overall errors. We next compare the methods in simulations of water, tungsten, and silica, examining physical properties, simulation stability, and convergence.

\subsection{Water: liquid properties and dynamical stability}\label{water-liquid-properties-and-dynamical-stability}

\begin{figure}[!tbp]
\centering
\includegraphics[width=\linewidth,height=.72\textheight,keepaspectratio]{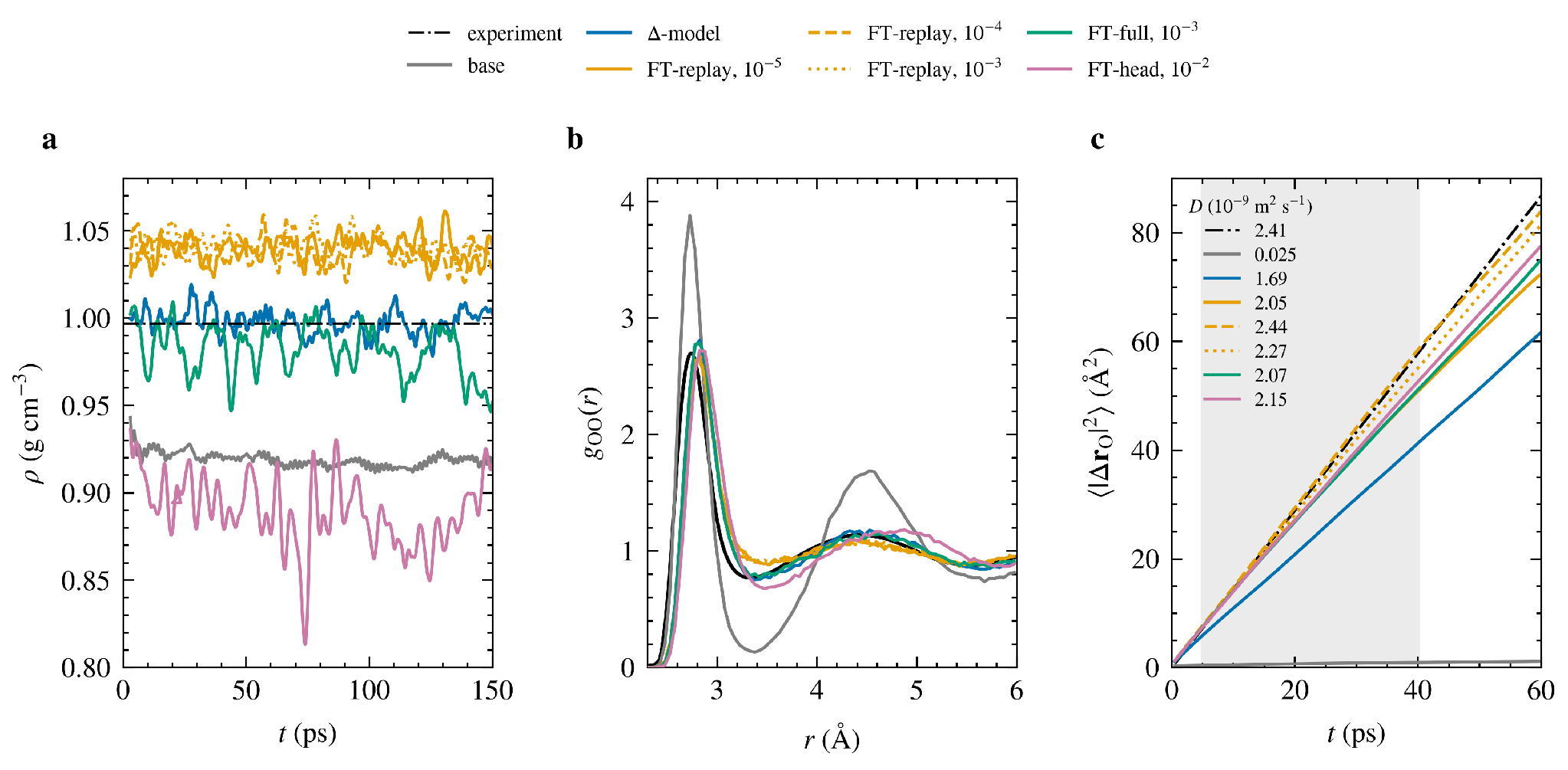}
\caption[\textbf{Liquid-water density, structure, and diffusion.}]{\textbf{Liquid-water density, structure, and diffusion.} a, NPT density at 300 K and 1 atm; the horizontal reference denotes experiment. b, Oxygen--oxygen pair distributions at each model's NPT equilibrium density, compared with neutron diffraction at 298 K \cite{ref41}. c, Oxygen mean-square displacement at the common experimental density; shading marks the diffusion-fitting window, inset values are uncorrected diffusion coefficients (10\textsuperscript{\ensuremath{-}9} m\textsuperscript{2} s\textsuperscript{\ensuremath{-}1}), and the reference line is 6Dt using experimental D \cite{ref40}. The curves show Base and the adapted models that completed NPT, including all three FT-replay settings. Averaging and fitting procedures are given in Methods.}
\label{fig:3}
\end{figure}

The unadapted MACE-MPA-0 model remains dynamically stable, but its liquid-water density is about 8\% below experiment, its local structure is overordered, and its diffusion coefficient is nearly two orders of magnitude too low (Fig.~\ref{fig:3}). We adapt the models using MB-pol reference data \cite{ref09a,ref09b,ref09c,ref10} and evaluate density, radial distribution functions, and diffusion coefficients. These properties are not fitted directly during training and test whether improved energy, force, and stress predictions lead to a more accurate description of liquid water.

In 150-ps NPT simulations at 300 K and 1 atm, the base model, the \ensuremath{\Delta}-model, and all three Replay settings complete the calculations. Only one Full and one Head setting complete the simulations, while all Half and L2-SP settings become unstable; 12 of the 17 fine-tuned models do not complete the simulations (Supplementary Table S4). The instability takes the form of sustained expansion of the simulation cell. All L2-SP settings have held-out stress RMSEs of 0.024--0.046 GPa, lower than Replay's 0.078--0.079 GPa, yet all become unstable while every Replay setting completes the simulation. This shows that held-out predictive accuracy does not directly indicate stability in practical simulations.

Among models that complete the NPT simulations, the \ensuremath{\Delta}-model gives a mean density of 0.9976 \ensuremath{\pm} 0.0018 g cm\textsuperscript{\ensuremath{-}3}, consistent with the experimental value of 0.997 g cm\textsuperscript{\ensuremath{-}3}, and its oxygen--oxygen radial distribution function agrees well with experiment (Fig.~\ref{fig:3}a,b). All three Replay settings overestimate density by approximately 4\%, with little dependence on learning rate. The stable Full model gives 0.9746 g cm\textsuperscript{\ensuremath{-}3}, about 2\% below experiment, while the Head model is approximately 12\% underdense, a larger deviation than that of the base model.

In NVT simulations at the experimental density, all adapted models that pass the NPT test give diffusion coefficients of the same order as experiment, ranging from 1.69 to 2.44 \ensuremath{\times} 10\textsuperscript{\ensuremath{-}9} m\textsuperscript{2} s\textsuperscript{\ensuremath{-}1} compared with the experimental value of 2.41 \ensuremath{\times} 10\textsuperscript{\ensuremath{-}9} m\textsuperscript{2} s\textsuperscript{\ensuremath{-}1} \cite{ref40} (Fig.~\ref{fig:3}c). The \ensuremath{\Delta}-model gives 1.69 \ensuremath{\times} 10\textsuperscript{\ensuremath{-}9} m\textsuperscript{2} s\textsuperscript{\ensuremath{-}1}, below experiment; finite-size effects may contribute to this underestimate \cite{ref24}. These calculations compare transport at a common density. Both \ensuremath{\Delta}-learning and Replay maintain NPT stability, but \ensuremath{\Delta}-learning predicts the equilibrium density more accurately; at a common density, the other stable adapted models also substantially improve diffusion predictions.

\subsection{Tungsten: defect properties and dislocation pathways}\label{tungsten-defect-properties-and-dislocation-pathways}

\begin{figure}[!tbp]
\centering
\includegraphics[width=\linewidth,height=.72\textheight,keepaspectratio]{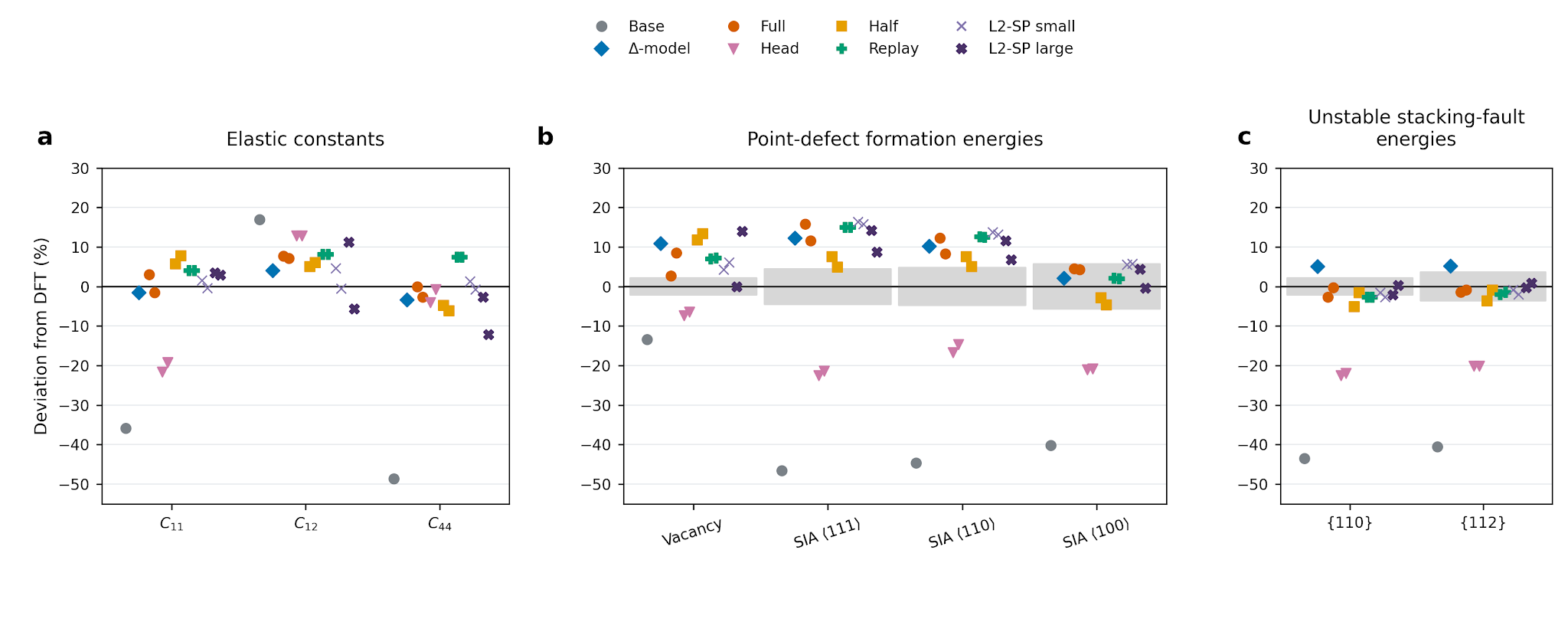}
\caption[\textbf{Conventional static properties of tungsten after adaptation.}]{\textbf{Conventional static properties of tungsten after adaptation.} Signed relative deviations from DFT for a, elastic constants; b, vacancy and self-interstitial formation energies; and c, unstable stacking-fault energies. Elastic references are C\textsubscript{11} = 522, C\textsubscript{12} = 195, and C\textsubscript{44} = 148 GPa \cite{ref17}. The vacancy reference is the midpoint, 3.29 eV, of the 3.22--3.36 eV range in ref. \cite{ref17}. Self-interstitial reference ranges are 9.55--10.44, 9.84--10.82, and 11.49--12.87 eV for \ensuremath{\langle}111\ensuremath{\rangle}, \ensuremath{\langle}110\ensuremath{\rangle}, and \ensuremath{\langle}100\ensuremath{\rangle}, respectively \cite{ref45,ref46,ref33}; relaxed stacking-fault ranges are 1.63--1.70 and 1.75--1.88 J m\textsuperscript{\ensuremath{-}2} for \{110\} and \{112\} \cite{ref48,ref49,ref50,ref51}. Range midpoints define zero deviation; grey bands show the published ranges, not statistical uncertainties. Method colors and markers follow Figure~\ref{fig:2}, with L2-SP small and large denoting \ensuremath{\lambda} = 10\textsuperscript{\ensuremath{-}5} and 10\textsuperscript{\ensuremath{-}3} for tungsten. Each point is one tested hyperparameter setting. Model values are listed in Supplementary Tables S5 and S6.}
\label{fig:4}
\end{figure}

Tungsten tests whether adaptation improves both defect properties and dislocation motion. The \ensuremath{\Delta}-model and most fine-tuning strategies reduce errors in elastic constants, point-defect formation energies, and unstable stacking-fault energies, whereas Head retains substantial underestimation of self-interstitial and stacking-fault energies (Fig.~\ref{fig:4}; Supplementary Tables S5 and S6). The closest agreement depends on the property, with no adaptation strategy consistently outperforming the others. All adapted models also complete the 300 eV NVE collision-cascade test, with total-energy changes no greater than 0.08 meV/atom, compared with an energy loss of 52.3 meV/atom for Base (Supplementary Section S3). Adaptation therefore improves energy conservation under the tested collision and integration conditions, although this alone does not establish the accuracy of the trajectories or defect products.

\begin{figure}[!tbp]
\centering
\includegraphics[width=\linewidth,height=.72\textheight,keepaspectratio]{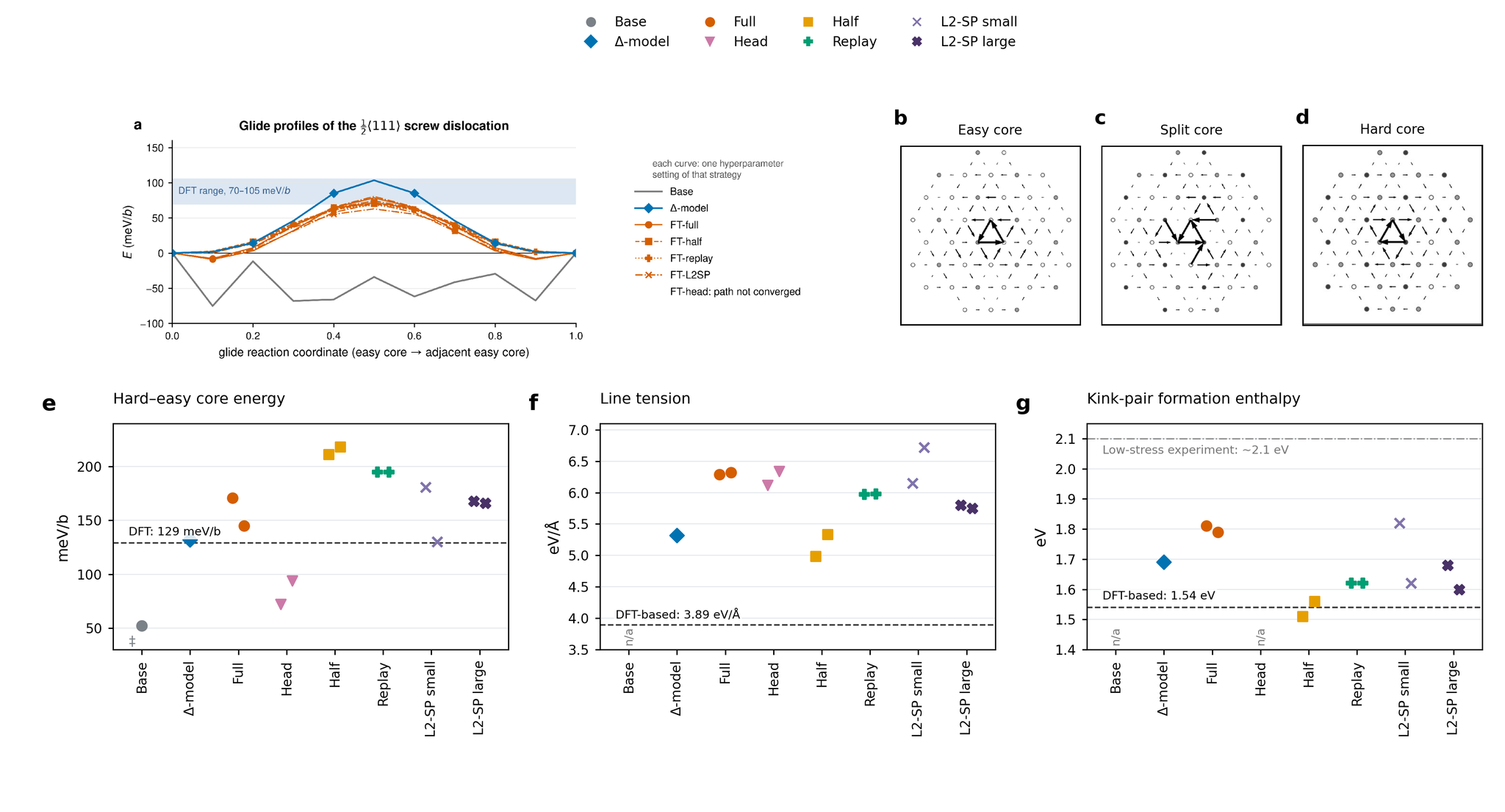}
\caption[\textbf{Screw-dislocation structures, migration paths, and energetics in tungsten.}]{\textbf{Screw-dislocation structures, migration paths, and energetics in tungsten.} a, Glide energy profiles between adjacent easy-core positions, with curve styles identified in the panel legend; the shaded band marks the 70--105 meV/b DFT literature interval compiled by Wang et al. \cite{ref33}. The base profile falls below the compact easy core, and neither Head setting gives a converged band. b--d, Differential-displacement maps illustrating easy, split, and hard cores, respectively. The easy and split examples are from the base model; the hard-core example is from the \ensuremath{\Delta}-model. Circles show atomic columns in three successive (111) layers, and arrows show relative displacement along the dislocation line. These examples illustrate core types rather than a same-model comparison. e, Hard--easy core energy differences. f, Line tensions. g, Zero-stress kink-pair formation enthalpies derived from each model's own line tension and Peierls profile. Panels e--g use the cylinder results in Supplementary Table S7; quadrupole calculations are retained as a geometry check in SI. The dashed line in e is the direct DFT reference, 129 meV/b \cite{ref32}. Dashed lines in f and g are DFT-parameterized model references, 3.89 eV/Å and 1.54 eV \cite{ref21}; the dash-dotted line in g marks the approximate kink-pair formation enthalpy of 2.1 eV inferred from low-stress flow measurements \cite{brunner2000tungsten}. The Base value marked ‡ in e compares the specified core configurations; its compact easy core is metastable. Each point in e--g is one tested setting, with colors and markers following Figure~\ref{fig:2}. L2-SP small and large use \ensuremath{\lambda} = 10\textsuperscript{\ensuremath{-}5} and 10\textsuperscript{\ensuremath{-}3}. n/a denotes an unavailable or unassigned value.}
\label{fig:5}
\end{figure}

Dislocation motion depends on the relative energies of core configurations and the paths connecting neighbouring stable positions. Easy, hard, and split cores have different local atomic arrangements (Fig.~\ref{fig:5}b--d), so reproducing a plausible core structure is only one part of this test. All models retain the compact easy core as a local minimum, but the Base glide profile falls below it and relaxation leads to a split core. Its compact easy core is therefore metastable within the explored configurations, and the resulting profile cannot be interpreted as a Peierls barrier between ground-state cores. The \ensuremath{\Delta}-model gives a converged migration path with a barrier of 103.5 meV/b. All fine-tuning strategies except Head also yield converged paths, with barriers of 62.9--80.6 meV/b (Fig.~\ref{fig:5}a; Supplementary Table S7). These values lie within or close to the 70--105 meV/b literature interval compiled by Wang et al. \cite{ref33}, who also obtained 89 meV/b by DFT. Ventelon et al. reported approximately 70 and 90 meV/b using two DFT implementations \cite{ventelon2013peierls}. Comparison with this interval does not establish a clear accuracy ranking between the adaptation routes. Neither Head setting yields a converged path, after 621 and 1,200 steps, respectively. These difficulties may reflect spurious corrugation of the potential-energy surface along dislocation glide, although non-convergence alone cannot distinguish this from sensitivity to path initialization or optimization settings. Thus, successful core relaxation and improved energy conservation in collision dynamics do not guarantee a well-described migration path.

Similar migration barriers can nevertheless accompany different errors in core energetics. We therefore compare the hard--easy energy difference, $\Delta E_{\mathrm{h-e}}$, obtained from separate relaxations of the two core configurations. This probes an additional part of the core-energy landscape rather than the migration barrier itself. The \ensuremath{\Delta}-model gives 132 meV/b, only 2.3\% above the DFT reference of 129 meV/b \cite{ref32} (Fig.~\ref{fig:5}e). Full, Replay, and Half give 145--171, 195, and 211--218 meV/b, respectively, despite their reasonable Peierls barriers. The two Half settings have absolute errors of 82 and 89 meV/b, exceeding the Base error of 77 meV/b; the Base comparison refers to the specified easy and hard configurations, with the easy core remaining metastable. Fine-tuning accuracy also depends on the setting: one L2-SP model gives 130 meV/b, whereas both Head models underestimate the energy difference. When absolute relative errors are averaged over all tested settings within each strategy, only \ensuremath{\Delta}-learning falls below 10\%. Full and Replay have lower energy and force errors than the \ensuremath{\Delta}-model on the tungsten defect hold-out set, yet neither reproduces $\Delta E_{\mathrm{h-e}}$ as accurately. Held-out accuracy therefore does not directly determine the ranking for this dislocation property.

Line tension and zero-stress kink-pair formation enthalpy extend the comparison from straight cores to dislocation bending and local advance (Fig.~\ref{fig:5}f,g). Line tension measures the energetic cost of bending the line, while kink-pair formation allows a segment to advance to a neighbouring glide position. All adapted models overestimate the DFT-parameterized line-tension reference of 3.89 eV/Å \cite{ref21}: the \ensuremath{\Delta}-model gives 5.32 eV/Å and fine-tuned models give 4.98--6.72 eV/Å. The available kink-pair formation enthalpies span 1.51--1.82 eV, including 1.69 eV for the \ensuremath{\Delta}-model, compared with the DFT-parameterized reference of 1.54 eV \cite{ref21}. These enthalpies are calculated using each model's own line tension and Peierls profile, so agreement in the derived quantity does not establish that both inputs are accurate. The shared line-tension overestimate shows that improvements for straight dislocations do not fully extend to line bending.

The lightweight \ensuremath{\Delta} correction thus improves conventional defect properties and gives both a reasonable migration barrier and an accurate hard--easy energy difference. Most fine-tuning strategies also recover reasonable barriers, but their accuracy for other core configurations varies substantially, and Half worsens the hard--easy energy difference relative to Base. Together with the line-tension error shared by all adapted models, these results show why adaptation must be assessed through several application-level properties rather than a single barrier or held-out error.

\subsection{Silica: equations of state and phase transitions}\label{silica-equations-of-state-and-phase-transitions}

Silica tests whether adaptation captures the relative energies of polymorphs and their phase transitions. These polymorphs differ substantially in density, yet their energy differences are often only tens of meV per atom, so small energy errors can change their predicted relative stability. Using SCAN data as the reference \cite{ref08}, we compare the energy--volume relations of five polymorphs, followed by pressure-induced solid--solid transitions and the quartz \ensuremath{\alpha}--\ensuremath{\beta} transition. These tests extend the assessment from energies and forces of individual configurations to equilibrium properties and finite-temperature phase behaviour.

\begin{figure}[!tbp]
\centering
\includegraphics[width=\linewidth,height=.72\textheight,keepaspectratio]{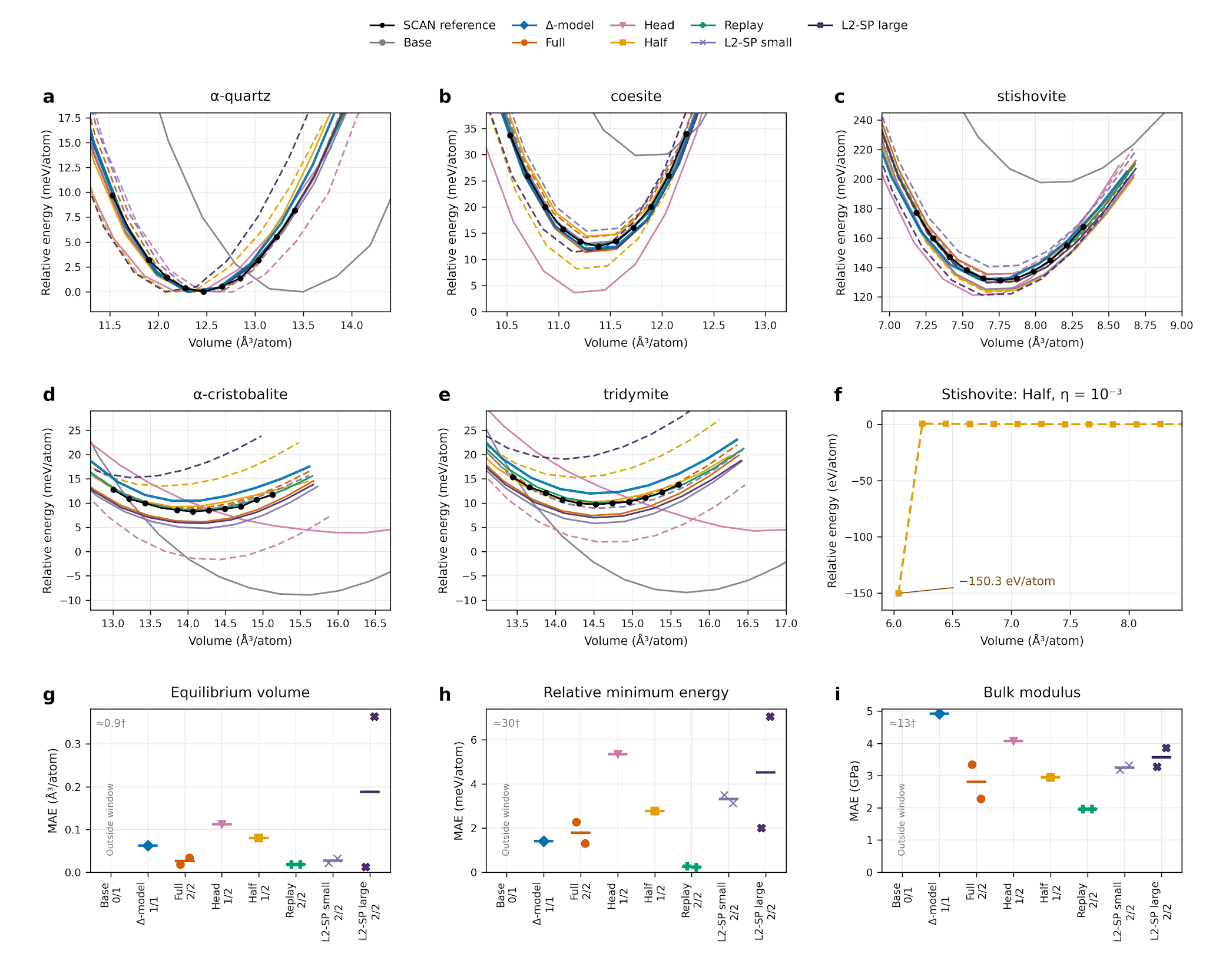}
\caption[\textbf{Silica equations of state and an anomalous response under compression.}]{\textbf{Silica equations of state and an anomalous response under compression.} a--e, Energy--volume curves for \ensuremath{\alpha}-quartz, coesite, stishovite, \ensuremath{\alpha}-cristobalite and tridymite. All energies in a--f are relative to the minimum energy of \ensuremath{\alpha}-quartz for the same model; SCAN energies use the SCAN \ensuremath{\alpha}-quartz minimum. Black lines show the SCAN reference, with circles marking directly extracted reference points; interpolated or partly obscured reference entries are included in the connecting lines only. Colors identify adaptation strategies consistently with Figures 2, 4 and 5. Solid and dashed curves denote the lower and higher learning rates within each strategy (Head: 10\textsuperscript{\ensuremath{-}3} and 10\textsuperscript{\ensuremath{-}2}; other fine-tuning strategies: 10\textsuperscript{\ensuremath{-}4} and 10\textsuperscript{\ensuremath{-}3}). L2-SP small and large denote \ensuremath{\lambda} = 3\ensuremath{\times}10\textsuperscript{\ensuremath{-}7} and 3\ensuremath{\times}10\textsuperscript{\ensuremath{-}5}. f, Compressed-stishovite results for Half at \ensuremath{\eta} = 10\textsuperscript{\ensuremath{-}3}, including the anomalous point at 6.04 Å\textsuperscript{3}/atom and \ensuremath{\mathord{-}}150.3 eV/atom. Panel f uses eV/atom, whereas a--e use meV/atom. Lines connect discrete data points and do not resolve the precise onset of collapse. g--i, Mean absolute errors of equilibrium volume, relative minimum energy and bulk modulus from Supplementary Table S8. Points show valid individual settings; short horizontal lines show their strategy means. Relative-energy errors exclude \ensuremath{\alpha}-quartz. Counts below method names indicate valid/total settings. Base and Head at \ensuremath{\eta} = 10\textsuperscript{\ensuremath{-}3} have fitted minima outside the sampled windows, and Half at \ensuremath{\eta} = 10\textsuperscript{\ensuremath{-}3} has a failed compressed-stishovite relaxation; these settings are excluded from the means. †, Approximate Base diagnostic-fit errors (\ensuremath{\approx}0.9 Å\textsuperscript{3}/atom, \ensuremath{\approx}30 meV/atom and \ensuremath{\approx}13 GPa), shown as annotations only; they do not represent valid EOS scores.}
\label{fig:6}
\end{figure}

Most adapted models improve the polymorph energy--volume relations, but not all recover the correct relative-energy ordering (Fig.~\ref{fig:6}a--e). Base places \ensuremath{\alpha}-cristobalite and tridymite below \ensuremath{\alpha}-quartz in energy, incorrectly predicting their relative stability. Comparing the lowest sampled energy of each phase, Full, Replay and the \ensuremath{\Delta}-model reproduce the SCAN ordering of all five polymorphs. Both Head settings, and one setting each of Half and L2-SP, fail to recover the complete ordering (Table~\ref{tab:2}). Among settings with valid equation-of-state (EOS) fits, Replay gives the smallest mean errors in equilibrium volume, relative minimum energy and bulk modulus (Fig.~\ref{fig:6}g--i). \ensuremath{\Delta}-learning also recovers the relative energies well, although its bulk-modulus error is larger than that of most fine-tuning strategies. Quantitative EOS errors include only valid fits; relative-energy ordering is assessed separately (Supplementary Tables S8, S11 and S12).

Improved predictions near equilibrium do not eliminate anomalous responses under compression. Half at \ensuremath{\eta} = 10\textsuperscript{\ensuremath{-}3} exhibits an anomalous energy drop in compressed stishovite: at approximately 6.04 Å\textsuperscript{3}/atom, its energy falls to \ensuremath{\mathord{-}}150.3 eV/atom relative to its \ensuremath{\alpha}-quartz minimum (Fig.~\ref{fig:6}f). Analysis of the relaxation trajectory shows that the structure evolves into an unphysical configuration. We examine this structural collapse and the associated energy response in the Discussion.

\begin{figure}[!tbp]
\centering
\includegraphics[width=\linewidth,height=.72\textheight,keepaspectratio]{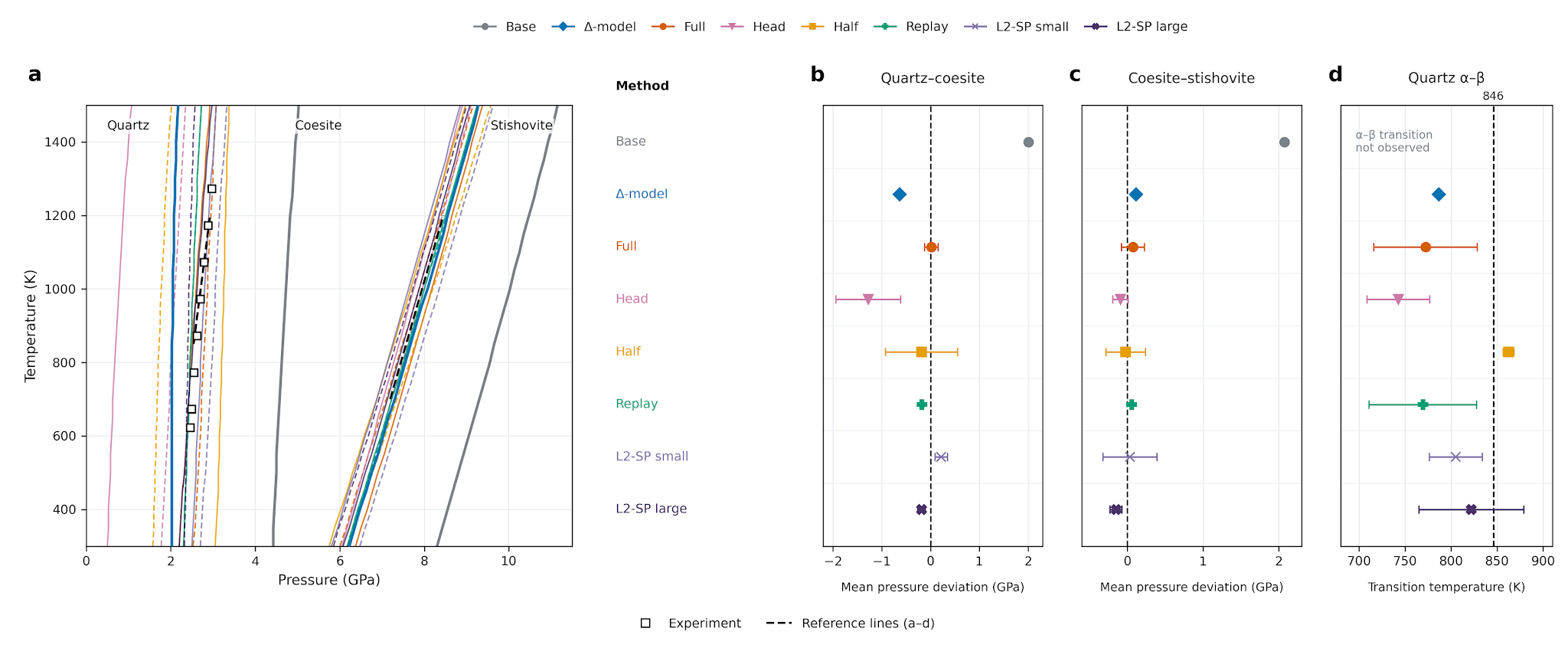}
\caption[\textbf{Silica phase boundaries and method-level comparison of phase-transition predictions.}]{\textbf{Silica phase boundaries and method-level comparison of phase-transition predictions.} a, Quartz--coesite and coesite--stishovite boundaries from quasi-harmonic Gibbs free energies for all fourteen models. Open squares show the quartz--coesite measurements of Bohlen and Boettcher \cite{ref34b}. Black dashed segments show the adopted linear approximations to the thermodynamic boundaries of Akaogi et al. \cite{ref35}. Model curves use the 0.025 GPa pressure-grid values, sampled every 50 K, without smoothing. Solid and dashed model curves indicate the lower and higher learning rates within each strategy. b,c, Mean signed pressure deviations for quartz--coesite and coesite--stishovite, respectively, with positive values indicating overprediction. Each model's deviation is first averaged over reference temperatures, then equally over settings within each method. Quartz--coesite uses eight experimental temperatures over 623--1273 K, with model pressures interpolated in temperature; coesite--stishovite uses eleven temperatures at 50 K intervals over 700--1200 K against the adopted thermodynamic reference line. Dashed vertical lines denote zero deviation. d, Mean quartz \ensuremath{\alpha}--\ensuremath{\beta} transition temperatures across settings; the dashed line marks the approximate experimental transition temperature of 846 K \cite{bastie1985quartz}. In b--d, symbols denote method means and horizontal whiskers span the minimum and maximum setting values, not confidence intervals or fit standard errors. No range is drawn for a single setting or coincident values. No \ensuremath{\alpha}--\ensuremath{\beta} transition is observed for Base over the simulated temperature range. Colors and markers follow Figures 2, 4--6; L2-SP small and large use \ensuremath{\lambda} = 3\ensuremath{\times}10\textsuperscript{\ensuremath{-}7} and 3\ensuremath{\times}10\textsuperscript{\ensuremath{-}5}. All thirteen adapted models are included. Supplementary Table S9 lists each setting's pressure deviations, absolute errors and $T_{\mathrm{c}}$ with its 1\ensuremath{\sigma} Landau-fit standard error; these fit errors are not included in the whiskers shown here. The Base quartz--coesite boundary and associated deviations are diagnostic: Base quartz has imaginary phonon modes omitted from the thermodynamic sums. Adapted-model phase boundaries remain subject to completion of phonon-stability checks (Supplementary Section S4).}
\label{fig:7}
\end{figure}

Adaptation substantially reduces the pressure bias of the solid--solid phase boundaries obtained from quasi-harmonic free-energy crossings (Fig.~\ref{fig:7}a--c). Over the reference temperatures considered, Base overestimates the quartz--coesite and coesite--stishovite transition pressures by approximately 2 GPa on average relative to the experimental quartz--coesite points of Bohlen and Boettcher and the adopted thermodynamic reference for coesite--stishovite \cite{ref34b,ref35}. \ensuremath{\Delta}-learning reduces the mean coesite--stishovite bias to approximately +0.11 GPa, but retains a systematic underestimate of approximately \ensuremath{\mathord{-}}0.63 GPa for quartz--coesite; Full and Replay give smaller mean biases for the latter boundary. Some fine-tuning strategies show substantial variation between parameter settings, indicating that phase-boundary predictions also depend on the adaptation settings. The Base quartz--coesite result is diagnostic because imaginary quartz modes were omitted from its QHA free energy; phonon-stability checks for the adapted models remain incomplete (Methods and Supplementary Section S4).

The quartz \ensuremath{\alpha}--\ensuremath{\beta} transition provides a further test of finite-temperature structural changes (Fig.~\ref{fig:7}d). Base shows no observable \ensuremath{\alpha}--\ensuremath{\beta} transition over the simulated temperature range, whereas all adapted models exhibit transition signatures from which transition temperatures can be fitted. The fitted central values span 708--879 K, compared with the approximate experimental transition temperature of 846 K \cite{bastie1985quartz}. \ensuremath{\Delta}-learning gives 787 \ensuremath{\pm} 82 K, where the uncertainty is the 1\ensuremath{\sigma} fit standard error. Variation between settings and the fit uncertainties do not establish a consistently more accurate adaptation route for this test (Supplementary Table S9). Most adapted models improve silica equilibrium properties and phase-transition predictions, but some settings retain incorrect relative-energy ordering or develop anomalous energy drops under strong compression. These results show why average errors should be complemented by checks of relative phase stability and structural response.

\section{Discussion}\label{discussion}

Predictive accuracy after adaptation and reliability in practical simulations need to be assessed separately (Table~\ref{tab:2}). \ensuremath{\Delta}-learning and several fine-tuning strategies improve target properties, but low held-out errors do not guarantee correct relative-energy ordering or physically reasonable structural responses during simulation. Across the tested tasks, \ensuremath{\Delta}-learning and Replay avoid the anomalous behaviour that invalidates calculations, whereas some settings of the other strategies exhibit unphysical expansion, local structural collapse or difficulties in path optimization. Beyond comparing errors, it is therefore necessary to understand how adaptation changes the response to structural variations that are poorly constrained by the training data.

\begin{table}[!tbp]
\small\setlength{\tabcolsep}{3pt}\renewcommand{\arraystretch}{1.17}
\caption[\textbf{Accuracy and calculation outcomes across adaptation methods.}]{\textbf{Accuracy and calculation outcomes across adaptation methods.} Each cell summarizes the tested settings of one method using the row-specific criterion. \ensuremath{\circ}, criterion met; \ensuremath{\triangle}, finite valid results outside the criterion; \ensuremath{\times}, no valid result or a qualitative failure. \ensuremath{\circ}/\ensuremath{\times} and \ensuremath{\triangle}/\ensuremath{\times} indicate partial failure. Blank cells indicate insufficient information. Quantitative errors are averaged over valid evaluated settings; L2-SP large uses the largest \ensuremath{\lambda} for each material (water and silica: 3\ensuremath{\times}10\textsuperscript{\ensuremath{-}5}; tungsten: 10\textsuperscript{\ensuremath{-}3}); small includes the remaining coefficients (water: 3\ensuremath{\times}10\textsuperscript{\ensuremath{-}7} and 3\ensuremath{\times}10\textsuperscript{\ensuremath{-}6}; silica: 3\ensuremath{\times}10\textsuperscript{\ensuremath{-}7}; tungsten: 10\textsuperscript{\ensuremath{-}5}). Errors are averaged equally over valid settings within each group. Numerical scores and coverage are given in Supplementary Tables S11 and S12.}\label{tab:2}
\begin{tabular}{@{}
  >{\raggedright\arraybackslash}p{(\columnwidth - 16\tabcolsep) * \real{0.24}}
  >{\raggedright\arraybackslash}p{(\columnwidth - 16\tabcolsep) * \real{0.14}}
  >{\raggedright\arraybackslash}p{(\columnwidth - 16\tabcolsep) * \real{0.065}}
  >{\raggedright\arraybackslash}p{(\columnwidth - 16\tabcolsep) * \real{0.078}}
  >{\raggedright\arraybackslash}p{(\columnwidth - 16\tabcolsep) * \real{0.081}}
  >{\raggedright\arraybackslash}p{(\columnwidth - 16\tabcolsep) * \real{0.085}}
  >{\raggedright\arraybackslash}p{(\columnwidth - 16\tabcolsep) * \real{0.105}}
  >{\raggedright\arraybackslash}p{(\columnwidth - 16\tabcolsep) * \real{0.103}}
  >{\raggedright\arraybackslash}p{(\columnwidth - 16\tabcolsep) * \real{0.103}}@{}}
\toprule
\textbf{Property} & \textbf{Criterion} & \textbf{\ensuremath{\Delta}} & \textbf{Full} & \textbf{Half} & \textbf{Head} & \textbf{Replay} & \textbf{L2-SP\newline{} small} & \textbf{L2-SP\newline{} large} \\
\midrule
Water \textbar{} Density & \ensuremath{\leq}2\% & \ensuremath{\circ} & \ensuremath{\triangle}/\ensuremath{\times} & \ensuremath{\times} & \ensuremath{\triangle}/\ensuremath{\times} & \ensuremath{\triangle} & \ensuremath{\times} & \ensuremath{\times} \\
Water \textbar{} Diffusion & \ensuremath{\leq}20\% & \ensuremath{\triangle} & \ensuremath{\circ}/\ensuremath{\times} & \ensuremath{\times} & \ensuremath{\circ}/\ensuremath{\times} & \ensuremath{\circ} & \ensuremath{\times} & \ensuremath{\times} \\
W \textbar{} Elastic tensor & \ensuremath{\leq}10\% & \ensuremath{\circ} & \ensuremath{\circ} & \ensuremath{\circ} & \ensuremath{\triangle} & \ensuremath{\circ} & \ensuremath{\circ} & \ensuremath{\circ} \\
W \textbar{} Point defects & \ensuremath{\leq}15\% & \ensuremath{\circ} & \ensuremath{\circ} & \ensuremath{\circ} & \ensuremath{\circ} & \ensuremath{\circ} & \ensuremath{\circ} & \ensuremath{\circ} \\
W \textbar{} Stacking faults & \ensuremath{\leq}10\% & \ensuremath{\circ} & \ensuremath{\circ} & \ensuremath{\circ} & \ensuremath{\triangle} & \ensuremath{\circ} & \ensuremath{\circ} & \ensuremath{\circ} \\
W \textbar{} Core ordering & Correct ordering & \ensuremath{\circ} & \ensuremath{\circ} & \ensuremath{\circ} & \ensuremath{\circ} & \ensuremath{\circ} & \ensuremath{\circ} & \ensuremath{\circ} \\
W \textbar{} Peierls barrier & 70--105 meV/b & \ensuremath{\circ} & \ensuremath{\circ} & \ensuremath{\circ} & \ensuremath{\times} & \ensuremath{\triangle} & \ensuremath{\triangle} & \ensuremath{\circ} \\
W \textbar{} Hard--easy core \ensuremath{\Delta}E & \ensuremath{\leq}10\% & \ensuremath{\circ} & \ensuremath{\triangle} & \ensuremath{\triangle} & \ensuremath{\triangle} & \ensuremath{\triangle} & \ensuremath{\triangle} & \ensuremath{\triangle} \\
W \textbar{} Line tension & \ensuremath{\leq}50\% & \ensuremath{\circ} & \ensuremath{\triangle} & \ensuremath{\circ} & \ensuremath{\triangle} & \ensuremath{\triangle} & \ensuremath{\triangle} & \ensuremath{\circ} \\
SiO\textsubscript{2} \textbar{} Polymorph ordering & SCAN order & \ensuremath{\circ} & \ensuremath{\circ} & \ensuremath{\circ}/\ensuremath{\times} & \ensuremath{\times} & \ensuremath{\circ} & \ensuremath{\circ} & \ensuremath{\circ}/\ensuremath{\times} \\
SiO\textsubscript{2} \textbar{} Equilibrium volumes & \ensuremath{\leq}0.2 Å\textsuperscript{3}/atom & \ensuremath{\circ} & \ensuremath{\circ} & \ensuremath{\circ}/\ensuremath{\times} & \ensuremath{\circ}/\ensuremath{\times} & \ensuremath{\circ} & \ensuremath{\circ} & \ensuremath{\circ} \\
SiO\textsubscript{2} \textbar{} Relative energies & \ensuremath{\leq}2 meV/atom & \ensuremath{\circ} & \ensuremath{\circ} & \ensuremath{\triangle}/\ensuremath{\times} & \ensuremath{\triangle}/\ensuremath{\times} & \ensuremath{\circ} & \ensuremath{\triangle} & \ensuremath{\triangle} \\
SiO\textsubscript{2} \textbar{} Bulk moduli & \ensuremath{\leq}3 GPa & \ensuremath{\triangle} & \ensuremath{\circ} & \ensuremath{\circ}/\ensuremath{\times} & \ensuremath{\triangle}/\ensuremath{\times} & \ensuremath{\circ} & \ensuremath{\triangle} & \ensuremath{\triangle} \\
SiO\textsubscript{2} \textbar{} Quartz--coesite & \ensuremath{\leq}0.5 GPa & \ensuremath{\triangle} & \ensuremath{\circ} & \ensuremath{\triangle} & \ensuremath{\triangle} & \ensuremath{\circ} & \ensuremath{\circ} & \ensuremath{\circ} \\
SiO\textsubscript{2} \textbar{} Coesite--stishovite & \ensuremath{\leq}0.5 GPa & \ensuremath{\circ} & \ensuremath{\circ} & \ensuremath{\circ} & \ensuremath{\circ} & \ensuremath{\circ} & \ensuremath{\circ} & \ensuremath{\circ} \\
SiO\textsubscript{2} \textbar{} Quartz \ensuremath{\alpha}--\ensuremath{\beta} $T_{\mathrm{c}}$ & \ensuremath{\leq}75 K & \ensuremath{\circ} & \ensuremath{\circ} & \ensuremath{\circ} & \ensuremath{\triangle} & \ensuremath{\triangle} & \ensuremath{\circ} & \ensuremath{\circ} \\
\botrule
\end{tabular}
\end{table}

The abnormal expansion of water and local collapse of silica involve conditions near or beyond the limits of training coverage, and thus also test stability under extrapolation. Water expansion begins at densities of approximately 0.8--0.9 g cm\textsuperscript{\ensuremath{-}3}, near or below the lower boundary of the training range of 0.899--1.062 g cm\textsuperscript{\ensuremath{-}3}, and proceeds towards still lower densities. The analysed silica collapse occurs at a volume approximately 12\% below the smallest training volume. \ensuremath{\Delta}-learning and Replay do not exhibit these anomalies in the corresponding tests, showing better stability under the extrapolative conditions examined here. Held-out configurations drawn from the adaptation data cannot adequately test these responses. Consistently, some water models have lower held-out stress errors than Replay yet still exhibit anomalous behaviour in variable-volume simulations. Accuracy within the training distribution cannot therefore be directly equated with simulation stability. Water training-density coverage is summarized in Supplementary Section S5.

\begin{figure}[!tbp]
\centering
\includegraphics[width=\linewidth,height=.72\textheight,keepaspectratio]{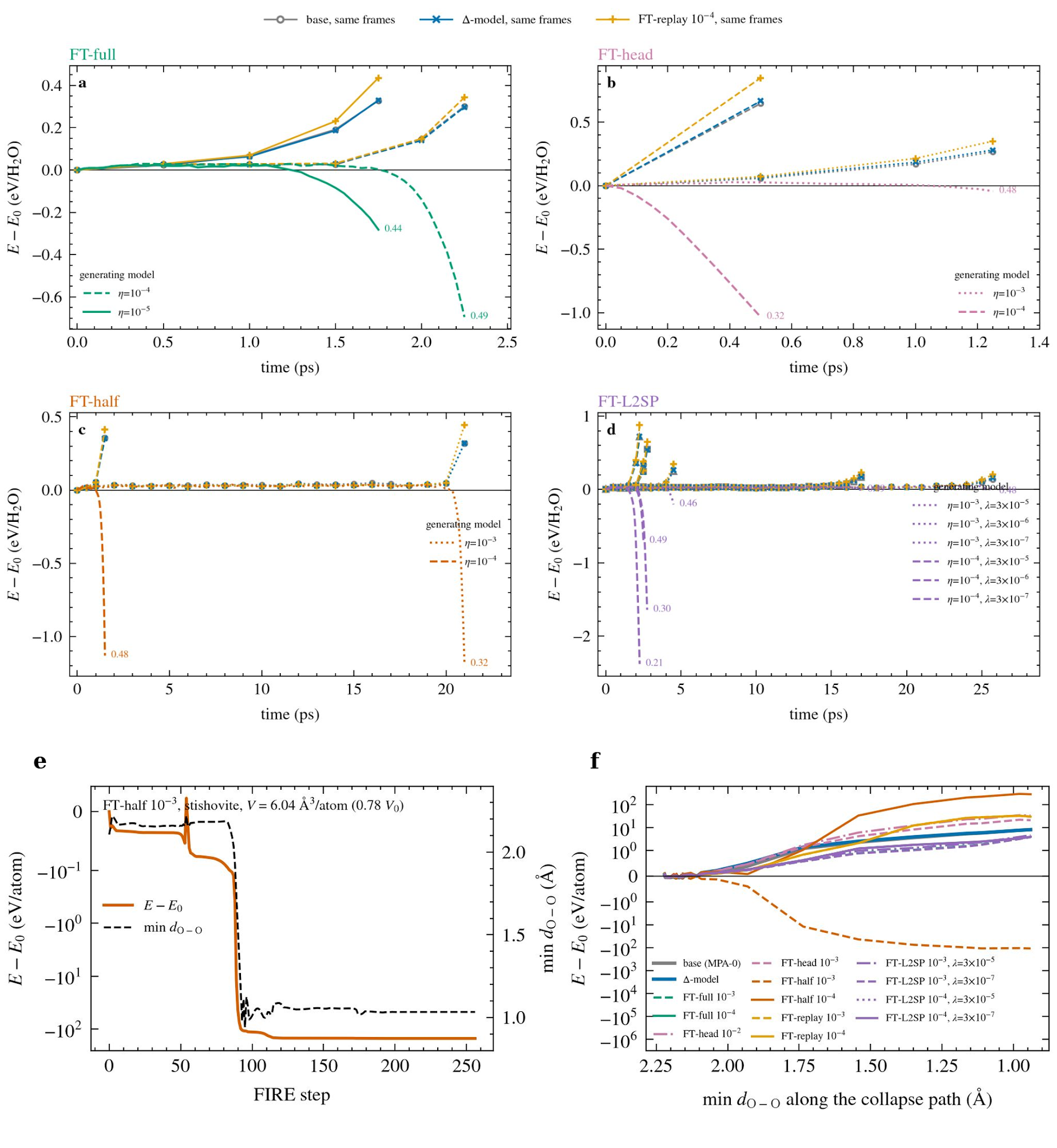}
\caption[\textbf{Energy responses along identical failure-path configurations.}]{\textbf{Energy responses along identical failure-path configurations.} (a--d) Failed water trajectories re-evaluated with the base, \ensuremath{\Delta} and Replay models; energies are relative to each model's initial value and expressed per H\textsubscript{2}O. Endpoint labels give density in g cm\textsuperscript{\ensuremath{-}3}. (e) Energy and minimum O--O distance during compressed-stishovite relaxation. (f) The same silica configurations evaluated by alternative models, with energy per atom plotted against minimum O--O distance. Panels e--f use signed logarithmic energy axes. The paths extend beyond training coverage; target-level reference energies were not calculated along them.}
\label{fig:8}
\end{figure}

To understand this difference, we compare the energies assigned by different models to identical configurations along the failure paths (Fig.~\ref{fig:8}). Along some abnormal water-expansion paths and the silica-collapse path, the model generating the configurations assigns progressively lower energy to the anomalous deformation, whereas Base, the \ensuremath{\Delta}-model and the compared Replay models assign increasing energy. Thus, some adaptation settings change the energy response in extrapolative regions so that abnormal deformation becomes energetically favourable along these paths. Although target-level reference energies are unavailable for these configurations, the comparison reveals distinct responses to the same deformation. Sustained potential-energy descent is not observed in every failed trajectory, and variable-volume water dynamics also involve pressure and temperature control. This analysis therefore identifies one failure pathway rather than a complete explanation of all anomalous behaviour.

Along these paths, \ensuremath{\Delta}-learning preserves the energy penalty assigned by Base to abnormal deformation. The total energy combines the pretrained contribution with an independent correction, whose observed change is insufficient to offset the increase in Base energy. Indeed, the nearly overlapping \ensuremath{\Delta}-model and Base curves in Fig.~\ref{fig:8} indicate that the correction changes little along these extrapolative paths, preserving the Base model's energy penalty for abnormal deformation. The total energy therefore still rises as abnormal expansion or collapse proceeds. This concerns the change in the correction along the path, not a small absolute correction or an assumption that it vanishes outside training coverage. Replay also retains an increasing energy response along the compared paths. This behaviour is therefore not unique to \ensuremath{\Delta}-learning; its practical distinction here is that a lightweight independent correction achieves it without replay data.

\begin{figure}[!tbp]
\centering
\includegraphics[width=\linewidth,height=.72\textheight,keepaspectratio]{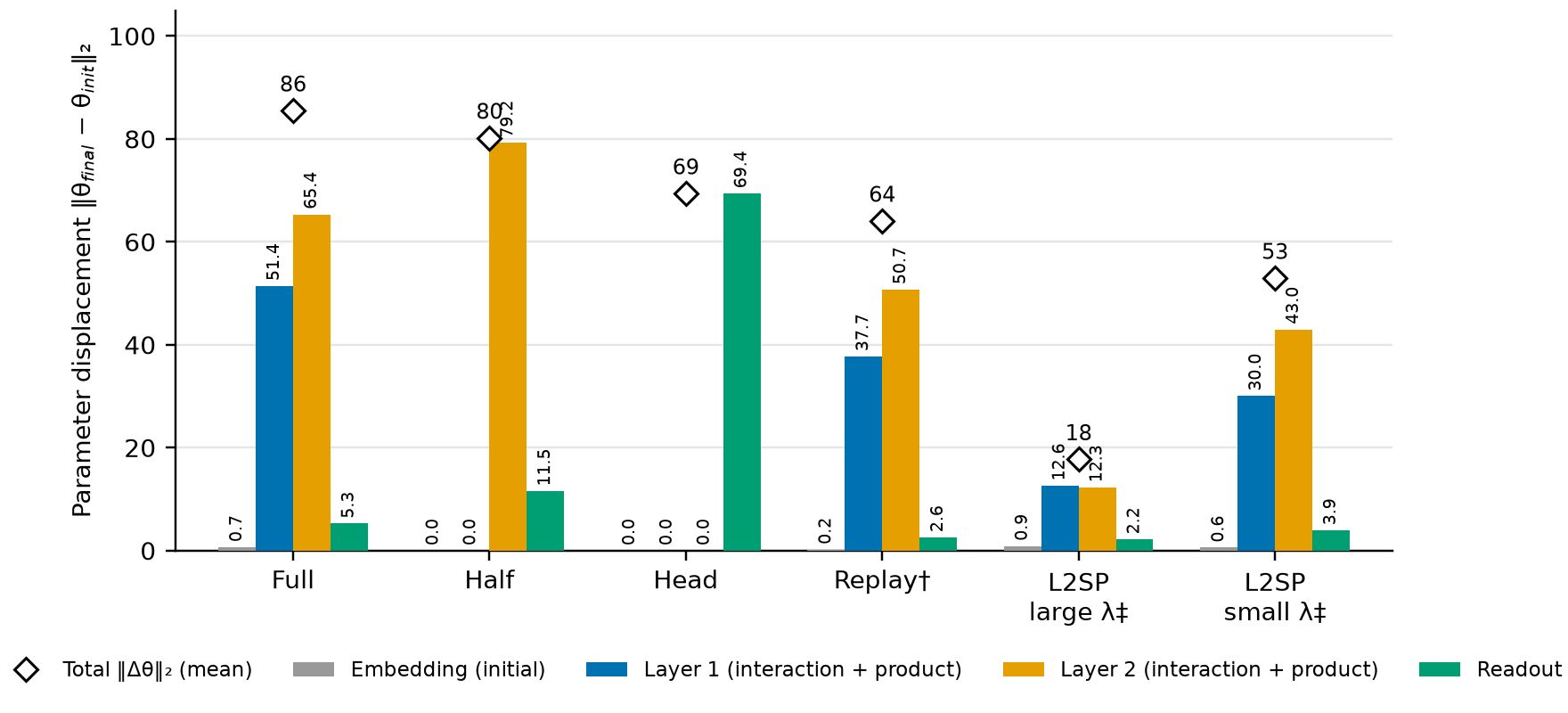}
\caption[\textbf{Concentration of parameter changes under restricted adaptation.}]{\textbf{Concentration of parameter changes under restricted adaptation.} Bars show mean absolute block displacement at \ensuremath{\eta} = 10\textsuperscript{\ensuremath{-}3} across water, SiO\textsubscript{2} and W; diamonds show mean total norms. Layers combine interaction and product parameters. Replay uses target-element rows and shared weights. Larger/smaller L2-SP coefficients are 3\ensuremath{\times}10\textsuperscript{\ensuremath{-}5}/3\ensuremath{\times}10\textsuperscript{\ensuremath{-}7} for water and silica and 10\textsuperscript{\ensuremath{-}3}/10\textsuperscript{\ensuremath{-}5} for W. Total norms are computed before averaging. Values include readouts; definitions and individual-system block displacements are given in Methods and Supplementary Table S10.}
\label{fig:9}
\end{figure}

The parameter-space analysis suggests a possible explanation for these anomalies (Fig.~\ref{fig:9}). Half and Head restrict the scope of adaptation by freezing parameters, while L2-SP penalizes displacement from pretrained weights. Such restrictions do not necessarily result in only modest adjustments to the model. With parameter freezing, updates can concentrate in the remaining trainable modules: averaged across the three systems at the same learning rate, the readout displacement increases from 5.3 in Full to 69.4 in Head, while the final-layer displacement increases from 65.4 in Full to 79.2 in Half. Reducing the number of trainable parameters can therefore concentrate the adjustments required for adaptation in a few modules rather than proportionally reducing their magnitude. We hypothesize that these concentrated updates can improve the fit to target data while substantially altering the energy response beyond training coverage, increasing the risk of anomalous behaviour. Restricting parameter updates and preserving pretrained model behaviour are therefore distinct objectives.

The central distinction is therefore how adaptation improves target predictions while retaining useful pretrained responses beyond the adaptation data. Along the examined failure paths, the lightweight \ensuremath{\Delta} correction preserves the Base model's energy penalty for abnormal deformation. Replay also retains this response in the comparisons performed, whereas \ensuremath{\Delta}-learning achieves it without replay data. Together, the property tests and failure-path analysis show why preserving reasonable structural responses is as important as reducing prediction errors when adapting a universal interatomic potential.

\section{Conclusion}\label{conclusion}

We revisited lightweight \ensuremath{\Delta}-learning through a comparison with five fine-tuning strategies across liquid water, tungsten defects and dislocations, and silica polymorphs and phase transitions. \ensuremath{\Delta}-learning achieves competitive accuracy across these diverse applications and, together with Replay, avoids anomalous behaviour that invalidates calculations in the tested tasks. Some settings of the other fine-tuning strategies reduce held-out errors yet retain incorrect relative-energy ordering or exhibit unphysical structural changes or difficulties in path optimization. These results establish the importance of assessing adapted potentials through physical properties and practical simulation behaviour alongside held-out errors.

Failure-path analysis identifies an important distinction between adaptation methods in their response to structural changes beyond training coverage. Along the examined abnormal-expansion and local-collapse paths, the \ensuremath{\Delta} correction changes little, allowing the total potential to retain the Base model's energy penalty for abnormal deformation. This directly explains the preservation of the energy response associated with its robust behaviour in these tests. Taken together, the three-system benchmark establishes lightweight \ensuremath{\Delta}-learning as a strong practical baseline for adapting universal interatomic potentials, combining predictive accuracy with simulation reliability without pretraining-data replay.

\clearpage
\section{Methods}\label{methods}

\subsection{Data and comparison design}\label{data-and-comparison-design}

The pretrained checkpoints and adaptation datasets are summarized in Table~\ref{tab:1}. MACE-MPA-0 medium is used for water and silica, and MACE-MP-0 medium (2023-12-03) for tungsten, without an added dispersion correction. The tungsten checkpoint was selected to provide a nontrivial adaptation problem: MACE-MPA-0 already predicts a Peierls barrier within the reference range and is retained as a cross-base comparison. The benchmark compares adaptation of these selected bases rather than ranking foundation models.

All adaptation strategies share the application-specific data partitions. Water uses the MB-pol-labelled liquid configurations \cite{ref09a,ref09b,ref09c,ref10}, with a density-stratified hold-out set. Tungsten combines radiation-damage configurations \cite{ref17} with dislocation-quadrupole configurations \cite{ref18}, holding out data separately by configuration class and source. Silica uses SCAN-labelled crystalline, liquid, quenched, amorphous, compressed and expanded configurations \cite{ref08}, with a hold-out set stratified by configuration group. Replay additionally uses 1,000 MPTrj configurations. Split counts are given in Table~\ref{tab:1}; water training-density coverage is summarized in Supplementary Section S5.

Held-out errors are evaluated separately for the two tungsten sources because their DFT settings differ, and for crystalline and disordered silica because their error scales differ. The condensed silica subsets in Fig.~\ref{fig:2} contain 285 crystalline and 141 disordered hold-out frames; the corresponding subset errors are listed in Supplementary Tables S1--S3. Energy RMSE is evaluated after removal of an optimal per-atom constant. This evaluation alignment is distinct from the training energy shifts described below. No separate validation set is used. All evaluations use the final checkpoint produced by training, rather than a checkpoint selected by validation performance.

\subsection{Model adaptation and training}\label{model-adaptation-and-training}

For \ensuremath{\Delta}-learning, the base potential is frozen and an independent MTP \cite{ref19,ref20} is fitted to residual labels. We denote the resulting adapted potential as the \ensuremath{\Delta}-model; only the correction is trained, without pretraining-data replay. The MTP correction uses its own descriptors, independent of the pretrained network; methods that train additional predictors on frozen internal descriptors extracted from the pretrained model are outside the scope of this comparison. Elemental shifts $c_\alpha$ are fitted by least squares on the training split, giving $E_{\mathrm{res}}(\mathbf{R}) = E_{\mathrm{ref}}(\mathbf{R}) - E_{\mathrm{base}}(\mathbf{R}) - \sum_\alpha N_\alpha c_\alpha$. Force and virial residuals are the corresponding reference-minus-base differences. The deployed energy is $E_{\mathrm{base}} + E_{\mathrm{MTP}} + \sum_\alpha N_\alpha c_\alpha$. The MTP cutoff is 5 Å, with level 16 for water and silica and level 24 for tungsten. Residual fitting uses MLIP-2 \cite{ref20}, BFGS with at most 1,000 iterations, and energy:force:virial weights of 1:10:1 where virials are available.

The two tungsten sources are aligned for their different energy reference levels. Separate residual energy shifts are fitted for the two sources; for fine-tuning, the dislocation energies are shifted onto the radiation-damage reference before training. The source-specific residual shifts are \ensuremath{\mathord{-}}0.104 and +1.604 eV/atom for the radiation-damage and dislocation datasets, respectively.

The five fine-tuning strategies and their hyperparameter grids are defined in Fig.~\ref{fig:1} and Table~\ref{tab:1}. The labels FT-full, FT-half, FT-head, FT-replay, and FT-L2SP denote Full, Half, Head, Replay, and L2-SP, respectively. Full updates all parameters; Half updates the final interaction/product block and readouts (52.8\% of parameters); Head updates the readouts only (0.33\%). All remaining parameters are frozen in Half and Head. Replay jointly trains target and pretraining heads with shared network parameters. All shared network parameters and both heads are trainable, using the target data together with the 1,000 MPTrj configurations described above. Fine-tuned models are element-pruned except Replay, which retains the multi-element network. Training uses energy:force:virial weights of 1:10:1 where available, float64 precision, a 150-epoch budget, batch sizes of 1 for water and 4 for tungsten and silica. Detailed training configurations will be provided in the accompanying GitHub repository.

L2-SP \cite{ref13} adds $\lambda \lVert \theta - \theta_0 \rVert_2^2$ to the task loss, with \ensuremath{\theta}\textsubscript{0} the pretrained parameters. All parameters remain trainable, and the independent coefficient \ensuremath{\lambda} controls the strength of this weight-anchoring penalty. The system-specific coefficients are calibrated against the converged Full model at \ensuremath{\eta} = 10\textsuperscript{\ensuremath{-}4}: the penalty at that reference displacement is set to a prescribed fraction of the reference task loss. Equivalently, $\lambda = f L_{\mathrm{ref}} / \lVert \theta_{\mathrm{Full}} - \theta_0 \rVert_2^2$, where $\theta_{\mathrm{Full}}$ and $L_{\mathrm{ref}}$ are the converged Full parameters and reference task loss, and f specifies the relative penalty strength. Multiple \ensuremath{\lambda} values are tested for each material (Table~\ref{tab:1}). The realized penalty is smaller because anchoring reduces displacement. Table~\ref{tab:1} lists the tested coefficients; model-level prediction errors are given in Supplementary Tables S1--S3.

\subsection{Property calculations and reliability tests}\label{property-calculations-and-reliability-tests}

All models are evaluated under the same protocol within each task. Reliability endpoints are task-specific: water trajectory completion, tungsten glide-path convergence and short-range dynamics, and silica EOS validity. Successful completion does not establish accuracy of the derived observable.

\subsubsection{Water}\label{water}

NPT simulations at 300 K and 1 atm determine equilibrium density and trajectory completion; NVT simulations at 300 K and the experimental density of 0.997 g cm\textsuperscript{\ensuremath{-}3} determine diffusion. Simulations use 256 water molecules, a 0.5 fs timestep and 150 ps duration, with a Nosé--Hoover thermostat and Parrinello--Rahman cell for NPT and a Bussi thermostat for NVT. The common water failure screen is triggered by a minimum interatomic distance below 0.6 Å, a force above 50 eV Å\textsuperscript{\ensuremath{-}1}, or a density excursion exceeding 50\% of the initial density. All failed runs trigger the lower-density limit; their outcomes and failure times are listed in Supplementary Table S4.

Density and pair distributions are averaged over 100--150 ps; pair distributions use per-frame density normalization. Diffusion coefficients are fitted from oxygen mean-square displacements with multiple time origins after 25 ps and lag times of 5--40 ps. Values are reported without finite-size correction. Figure~\ref{fig:3}a uses a 3 ps rolling mean for display.

\subsubsection{Tungsten}\label{tungsten}

The bcc lattice parameter and bulk modulus are obtained from Birch--Murnaghan fits; elastic responses are obtained from small strains. Point-defect formation energies use fixed-volume 4\ensuremath{\times}4\ensuremath{\times}4 supercells with atomic relaxation. Generalized stacking-fault energies are computed along \ensuremath{\langle}111\ensuremath{\rangle} on \{110\} and \{112\}, relaxing displacements normal to the fault plane. The point-defect and stacking-fault cell sizes and relaxation tolerances are given in Supplementary Section S3.

Screw-dislocation cores and Peierls paths use cylinders of radius 45 Å, periodic along the dislocation line, with atoms beyond 35 Å held fixed and at least 30 Å of lateral vacuum. All mobile atoms are separated from transverse periodic images by more than the effective receptive field of every model. The hard core is generated by reversing the displacement field of the easy core. The hard--easy energy difference, $\Delta E_{\mathrm{h-e}}$, is calculated from the total energies of the two relaxed cylinders and reported per Burgers vector b of dislocation line length. Differential-displacement maps characterize the relaxed cores. We use climbing-image NEB \cite{henkelman2000cineb} with 11 images, displacement-field-interpolated initial paths and a force tolerance of 0.03 eV Å\textsuperscript{\ensuremath{-}1}. Numerical convergence, the physical character of the path, and barrier accuracy are evaluated separately. Line tensions are obtained from relaxed, bent-line configurations using the measured core displacement; kink-pair enthalpies are computed from each model's own Peierls profile and line tension \cite{ref21,ref22,ref27}.

As a geometry check, $\Delta E_{\mathrm{h-e}}$ is also evaluated for all fourteen models in the 135-atom periodic quadrupole geometry represented in the dislocation dataset \cite{ref18}. Hachet et al. provide the DFT hard--easy energy reference for a 135-atom periodic cell \cite{ref32}. The cell tilt is relaxed to zero shear stress, and the hard-core columns are constrained to remain coplanar because the hard core is not locally stable in this cell, as in DFT. This cross-check is reported in Supplementary Section S3 and Table S7. The straight-core and NEB calculations use the 45 Å-radius cylinders described above. Line tensions use separate 30 Å-radius cylinders of length 2b (1,006 atoms), with a common lattice constant a\textsubscript{0} = 3.1838 Å for all models. The constrained bow-out protocol and the derived one-dimensional kink model are specified in Supplementary Section S3.

Short-range dynamics are tested in a 2,000-atom NVE cascade with a 300 eV primary knock-on along \ensuremath{\langle}135\ensuremath{\rangle}, a 0.15 fs timestep and 10 ps duration, without electronic stopping. Energy conservation and Wigner--Seitz defect counts are evaluated under identical conditions.

\subsubsection{Silica}\label{silica}

Equations of state use fixed-volume atomic relaxations at 14 volumes per polymorph and third-order Birch--Murnaghan fits. A fitted minimum outside the sampled window or a catastrophic relaxed configuration invalidates the setting for the required EOS comparison. Fits after screening pathological points are retained only as diagnostics. Relative minimum energies are referenced to \ensuremath{\alpha}-quartz for the same model; their mean absolute errors exclude \ensuremath{\alpha}-quartz, whose relative energy is zero by definition. Polymorph ordering is assessed separately using the lowest sampled energy of each of the five phases, rather than extrapolated fitted minima, against the SCAN order \ensuremath{\alpha}-quartz \textless{} \ensuremath{\alpha}-cristobalite \textless{} tridymite \textless{} coesite \textless{} stishovite. Counts of settings matching this order and the near-degenerate \ensuremath{\Delta}-model pair are documented in Supplementary Section S6. Elastic tensors use relaxed-ion stress--strain calculations with \ensuremath{\pm}0.5\% strains.

Solid--solid phase boundaries are calculated from QHA free-energy crossings using phonopy \cite{ref30}. Finite displacements of 0.02 Å are applied in 2\ensuremath{\times}2\ensuremath{\times}2 supercells for quartz (72 atoms), coesite (384), stishovite (48) and cristobalite (96), and a 1\ensuremath{\times}1\ensuremath{\times}1 cell for tridymite (144 atoms). Vibrational free energies use a \ensuremath{\Gamma}-centred 12\ensuremath{\times}12\ensuremath{\times}12 q mesh. Seven volumes spanning 0.88--1.12 V\textsubscript{0} are relaxed at fixed volume to 0.005 eV Å\textsuperscript{\ensuremath{-}1} with FixSymmetry. At temperatures from 0 to 1500 K in 50 K increments, F(V) is fitted to a Birch--Murnaghan form and converted to G(P) to locate phase crossings. Reported curves retain the grid point below the crossing on a 0.025 GPa pressure grid. Stability checks use q points commensurate with the phonon supercell; imaginary frequencies on an interpolated mesh alone are not taken as evidence of instability. Base \ensuremath{\alpha}-quartz has imaginary modes at commensurate q points, which phonopy omits from the thermodynamic sums; its quartz-containing phase boundary is therefore a diagnostic result rather than a validated stable-phase QHA prediction. Corresponding checks have not yet been completed for every adapted model. The scope of this limitation and pressure-averaging conventions are given in Supplementary Section S4 and Table S9.

The quartz \ensuremath{\alpha}--\ensuremath{\beta} transition is evaluated separately using 50 ps NPT simulations of 576 atoms at each sampled temperature, discarding the first 10 ps. Full at \ensuremath{\eta} = 10\textsuperscript{\ensuremath{-}4} and Replay at \ensuremath{\eta} = 10\textsuperscript{\ensuremath{-}3} each use 12 \ensuremath{\alpha}-started temperatures over 600--925 K; the other runs sample temperatures within 400--925 K. Four models additionally use \ensuremath{\beta}-started runs over 750--900 K. The \ensuremath{\alpha}-started c/a data are fitted to $c_0 + sT + A[\max(T_{\mathrm{c}} - T, 0)]^{2/3}$ \cite{ref25a,ref25b}, weighted by their per-point standard errors with absolute\_sigma enabled. The reported 1\ensuremath{\sigma} errors of $T_{\mathrm{c}}$ are obtained from the square roots of the fit-covariance diagonal entries; free-exponent fits are used only as a sensitivity check. All thirteen adapted models have fitted transition temperatures. No \ensuremath{\alpha}--\ensuremath{\beta} transition is observed for Base over the simulated range, and no reliable $T_{\mathrm{c}}$ is assigned. These estimates describe finite-time structural sampling rather than free-energy crossings (Supplementary Table S9).

\subsection{Failure-path and parameter analyses}\label{failure-path-and-parameter-analyses}

For Fig.~\ref{fig:8}, alternative models evaluate saved water and silica configurations without changing positions or cells. Each model's initial-frame energy is subtracted separately; differences are reported per H\textsubscript{2}O or per silica atom. Consequently, the difference between the plotted \ensuremath{\Delta}-model and Base curves gives the change in the correction relative to its initial value, not its absolute magnitude. The silica path is generated by FT-half at \ensuremath{\eta} = 10\textsuperscript{\ensuremath{-}3} during fixed-volume FIRE relaxation at 6.04 Å\textsuperscript{3}/atom, with the minimum O--O distance tracking collapse. Target-level reference energies are not available along these paths.

Water training-density coverage is summarized in Supplementary Section S5. Density identifies departures from the sampled scalar range without exhaustively characterizing local environments. NPT failure is assessed using the simulation criteria described above; no energy-descent criterion is used.

Figure~\ref{fig:9} reports absolute Euclidean parameter displacements $A = \lVert \theta - \theta_0 \rVert_2$, both for the total matched parameter set and for embedding, interaction/product and readout blocks. Replay is restricted to target-element rows and shared weights. Norms are computed separately for each material at \ensuremath{\eta} = 10\textsuperscript{\ensuremath{-}3} and then averaged across water, silica and W; block norms are not added to obtain the total norm. Individual-system block displacements and totals are listed in Supplementary Table S10. The metric depends on parameterization and is not a distance between potential-energy surfaces.

\subsection{Statistical treatment and software}\label{statistical-treatment-and-software}

Density and structural time-series estimates use five-block standard errors. The diffusion coefficients in Supplementary Table S4 are reported as point estimates. Each adaptation setting uses one training seed. Learning-rate and penalty sweeps are distinct model settings, not independent statistical replicates. Missing calculations are distinguished from attempted calculations that fail.

For Fig.~\ref{fig:2}d--f, each subset RMSE is normalized by the corresponding Base error, averaged equally over settings within each method, then equally over subsets within each material, and finally equally over the three materials. Tungsten stress includes only the defect subset because the dislocation frames have no virial labels. L2-SP large denotes the largest \ensuremath{\lambda} for each material; L2-SP small pools the remaining coefficients. For Fig.~\ref{fig:7}b,c, signed pressure deviations are first averaged over reference temperatures for each setting and then equally over settings; Fig.~\ref{fig:7}d similarly averages fitted $T_{\mathrm{c}}$ values. Whiskers in Fig.~\ref{fig:7}b--d show the minimum and maximum setting values, not fit uncertainties. Table~\ref{tab:2} uses the property-specific criteria and absolute-error aggregation documented in Supplementary Tables S11 and S12; these scores are distinct from the signed deviations in Fig.~\ref{fig:7}. Quantitative EOS averages exclude invalid fits, whereas the sampled polymorph-ordering assessment includes all settings and records incorrect orderings separately.

Calculations use ASE, MLIP-2 \cite{ref20}, mace-torch and phonopy \cite{ref30}; tungsten dislocation structures use matscipy \cite{ref28}. Static evaluations use float64 and MD uses float32. Additional property-specific calculation details are given in Supplementary Sections S2--S4.

\section{Data availability}\label{data-availability}

The adaptation datasets are public: the MB-pol water training set (Zenodo, CC-BY-4.0) \cite{ref10}; the tungsten radiation-damage database \cite{ref17} and w-14 dislocation database \cite{ref18}; the SCAN silica database (Zenodo) \cite{ref08}. Hold-out manifests, trained models, and evaluation outputs will be deposited with the final version.

\section{Code availability}\label{code-availability}

MLIP-2 is available under BSD-2 \cite{ref20}; mace-torch under MIT. The evaluation pipeline (residual construction, composite calculators, dislocation and phase-diagram drivers, figure scripts, job manifests) will be released with the final version.

\bibliography{references}
\end{document}

\maketitle

This supplement provides model-level prediction errors, simulation outcomes and physical properties for water, tungsten and silica. It also reports the training-density coverage relevant to water expansion and the block-resolved parameter changes used to interpret restricted adaptation. Calculation completion and property accuracy are reported separately.

\subsection{S1 Complete prediction errors}\label{s1-complete-prediction-errors}

Each row identifies one trained model. \ensuremath{\eta} is the learning rate and \ensuremath{\lambda} is the L2-SP coefficient. All settings use one training seed; different hyperparameter settings are not independent statistical replicates. Energy errors are per atom after removal of a constant energy offset. Force errors are in meV Å\textsuperscript{\ensuremath{-}1}. The tables distinguish the two tungsten data sources and the crystalline and disordered silica subsets, whose error scales differ.

\begingroup
\small\setlength{\tabcolsep}{3pt}\renewcommand{\arraystretch}{1.17}
\setlength{\LTcapwidth}{\textwidth}
\begin{longtable}{@{}
  >{\raggedright\arraybackslash}p{(\columnwidth - 10\tabcolsep) * \real{0.2137}}
  >{\raggedright\arraybackslash}p{(\columnwidth - 10\tabcolsep) * \real{0.1573}}
  >{\raggedright\arraybackslash}p{(\columnwidth - 10\tabcolsep) * \real{0.1573}}
  >{\raggedright\arraybackslash}p{(\columnwidth - 10\tabcolsep) * \real{0.1573}}
  >{\raggedright\arraybackslash}p{(\columnwidth - 10\tabcolsep) * \real{0.1573}}
  >{\raggedright\arraybackslash}p{(\columnwidth - 10\tabcolsep) * \real{0.1573}}@{}}
\caption[\textbf{Water hold-out errors for 28 density-stratified configurations}]{\textbf{Water hold-out errors for 28 density-stratified configurations}}\label{tab:S1}\\
\toprule
\textbf{Model} & \textbf{\ensuremath{\eta}} & \textbf{\ensuremath{\lambda}} & \textbf{Energy\newline{} meV/atom} & \textbf{Force\newline{} meV/Å} & \textbf{Stress\newline{} GPa} \\
\midrule
\endfirsthead
\toprule
\textbf{Model} & \textbf{\ensuremath{\eta}} & \textbf{\ensuremath{\lambda}} & \textbf{Energy\newline{} meV/atom} & \textbf{Force\newline{} meV/Å} & \textbf{Stress\newline{} GPa} \\
\midrule
\endhead
\midrule
\endfoot
\bottomrule
\endlastfoot
Base & --- & --- & 2.79 & 499.4 & 2.269 \\
\ensuremath{\Delta}-model & --- & --- & 0.41 & 47.1 & 0.027 \\
Full & 1e-5 & --- & 0.57 & 52.0 & 0.123 \\
Full & 1e-4 & --- & 0.19 & 29.0 & 0.045 \\
Full & 1e-3 & --- & 0.19 & 20.0 & 0.031 \\
Head & 1e-4 & --- & 12.96 & 153.9 & 5.691 \\
Head & 1e-3 & --- & 1.48 & 84.2 & 0.507 \\
Head & 1e-2 & --- & 0.28 & 51.9 & 0.089 \\
Half & 1e-4 & --- & 0.37 & 36.9 & 0.096 \\
Half & 1e-3 & --- & 0.13 & 22.4 & 0.033 \\
Replay & 1e-5 & --- & 0.29 & 24.2 & 0.078 \\
Replay & 1e-4 & --- & 0.29 & 24.2 & 0.079 \\
Replay & 1e-3 & --- & 0.3 & 24.2 & 0.079 \\
L2SP & 1e-4 & 3e-7 & 0.19 & 29.1 & 0.045 \\
L2SP & 1e-4 & 3e-6 & 0.19 & 29.3 & 0.045 \\
L2SP & 1e-4 & 3e-5 & 0.19 & 31.1 & 0.046 \\
L2SP & 1e-3 & 3e-7 & 0.21 & 20.5 & 0.024 \\
L2SP & 1e-3 & 3e-6 & 0.22 & 22.2 & 0.024 \\
L2SP & 1e-3 & 3e-5 & 0.23 & 25.4 & 0.036 \\
\end{longtable}
\endgroup

The water adaptation set contains 115 configurations. Stress errors are included because NPT calculations probe the model response to cell deformation; a small held-out stress error alone does not establish NPT reliability.

\begingroup
\small\setlength{\tabcolsep}{3pt}\renewcommand{\arraystretch}{1.17}
\setlength{\LTcapwidth}{\textwidth}
\begin{longtable}{@{}
  >{\raggedright\arraybackslash}p{(\columnwidth - 16\tabcolsep) * \real{0.1261}}
  >{\raggedright\arraybackslash}p{(\columnwidth - 16\tabcolsep) * \real{0.0855}}
  >{\raggedright\arraybackslash}p{(\columnwidth - 16\tabcolsep) * \real{0.0855}}
  >{\raggedright\arraybackslash}p{(\columnwidth - 16\tabcolsep) * \real{0.1171}}
  >{\raggedright\arraybackslash}p{(\columnwidth - 16\tabcolsep) * \real{0.1171}}
  >{\raggedright\arraybackslash}p{(\columnwidth - 16\tabcolsep) * \real{0.1171}}
  >{\raggedright\arraybackslash}p{(\columnwidth - 16\tabcolsep) * \real{0.1171}}
  >{\raggedright\arraybackslash}p{(\columnwidth - 16\tabcolsep) * \real{0.1171}}
  >{\raggedright\arraybackslash}p{(\columnwidth - 16\tabcolsep) * \real{0.1171}}@{}}
\caption[\textbf{Tungsten hold-out errors for radiation-damage and dislocation configurations}]{\textbf{Tungsten hold-out errors for radiation-damage and dislocation configurations}}\label{tab:S2}\\
\toprule
\textbf{Model} & \textbf{\ensuremath{\eta}} & \textbf{\ensuremath{\lambda}} & \textbf{Defects E} & \textbf{Defects F} & \textbf{Defects S\newline{} (GPa)} & \textbf{Disloc. E} & \textbf{Disloc. F} & \textbf{Disloc. S} \\
\midrule
\endfirsthead
\toprule
\textbf{Model} & \textbf{\ensuremath{\eta}} & \textbf{\ensuremath{\lambda}} & \textbf{Defects E} & \textbf{Defects F} & \textbf{Defects S\newline{} (GPa)} & \textbf{Disloc. E} & \textbf{Disloc. F} & \textbf{Disloc. S} \\
\midrule
\endhead
\midrule
\endfoot
\bottomrule
\endlastfoot
Base & --- & --- & 182.03 & 6432.8 & 5.262 & 33.54 & 403.3 & --- \\
\ensuremath{\Delta}-model & --- & --- & 49.42 & 276.0 & 2.175 & 0.42 & 54.8 & --- \\
Full & 1e-4 & --- & 14.95 & 182.6 & 0.798 & 0.7 & 59.3 & --- \\
Full & 1e-3 & --- & 20.4 & 247.7 & 0.688 & 0.61 & 49.5 & --- \\
Head & 1e-3 & --- & 124.82 & 1282.6 & 3.370 & 14.26 & 220.6 & --- \\
Head & 1e-2 & --- & 115.72 & 1219.7 & 3.282 & 12.71 & 217.8 & --- \\
Half & 1e-4 & --- & 35.94 & 296.1 & 1.316 & 1.43 & 84.1 & --- \\
Half & 1e-3 & --- & 38.52 & 331.4 & 1.263 & 0.84 & 78.9 & --- \\
Replay & 1e-4 & --- & 18.62 & 196.4 & 1.572 & 1.5 & 66.9 & --- \\
Replay & 1e-3 & --- & 18.57 & 198.9 & 1.574 & 1.51 & 66.9 & --- \\
L2SP & 1e-4 & 1e-5 & 19.01 & 333.8 & 0.958 & 0.81 & 65.7 & --- \\
L2SP & 1e-4 & 1e-3 & 29.28 & 323.5 & 1.160 & 0.93 & 73.8 & --- \\
L2SP & 1e-3 & 1e-5 & 37.3 & 267.5 & 1.300 & 1.44 & 72.5 & --- \\
L2SP & 1e-3 & 1e-3 & 81.21 & 399.7 & 1.544 & 0.91 & 81.5 & --- \\
\end{longtable}
\endgroup

The radiation-damage and dislocation hold-out sets contain 563 and 15 configurations, respectively. E: meV/atom; F: meV/Å. The base model is MACE-MP-0. The two sources are evaluated separately because their DFT reference settings differ. Stress RMSEs (S) for the defect subset are reported in GPa; none of the 15 dislocation frames has a virial label, so stress cannot be evaluated. These entries are marked by an em dash.

\begingroup
\small\setlength{\tabcolsep}{3pt}\renewcommand{\arraystretch}{1.17}
\setlength{\LTcapwidth}{\textwidth}
\begin{longtable}{@{}
  >{\raggedright\arraybackslash}p{(\columnwidth - 16\tabcolsep) * \real{0.1261}}
  >{\raggedright\arraybackslash}p{(\columnwidth - 16\tabcolsep) * \real{0.0855}}
  >{\raggedright\arraybackslash}p{(\columnwidth - 16\tabcolsep) * \real{0.0855}}
  >{\raggedright\arraybackslash}p{(\columnwidth - 16\tabcolsep) * \real{0.1171}}
  >{\raggedright\arraybackslash}p{(\columnwidth - 16\tabcolsep) * \real{0.1171}}
  >{\raggedright\arraybackslash}p{(\columnwidth - 16\tabcolsep) * \real{0.1171}}
  >{\raggedright\arraybackslash}p{(\columnwidth - 16\tabcolsep) * \real{0.1171}}
  >{\raggedright\arraybackslash}p{(\columnwidth - 16\tabcolsep) * \real{0.1171}}
  >{\raggedright\arraybackslash}p{(\columnwidth - 16\tabcolsep) * \real{0.1171}}@{}}
\caption[\textbf{Silica hold-out errors for crystalline and disordered configurations}]{\textbf{Silica hold-out errors for crystalline and disordered configurations}}\label{tab:S3}\\
\toprule
\textbf{Model} & \textbf{\ensuremath{\eta}} & \textbf{\ensuremath{\lambda}} & \textbf{Crystal E} & \textbf{Crystal F} & \textbf{Crystal S\newline{} (GPa)} & \textbf{Disord. E} & \textbf{Disord. F} & \textbf{Disord. S\newline{} (GPa)} \\
\midrule
\endfirsthead
\toprule
\textbf{Model} & \textbf{\ensuremath{\eta}} & \textbf{\ensuremath{\lambda}} & \textbf{Crystal E} & \textbf{Crystal F} & \textbf{Crystal S\newline{} (GPa)} & \textbf{Disord. E} & \textbf{Disord. F} & \textbf{Disord. S\newline{} (GPa)} \\
\midrule
\endhead
\midrule
\endfoot
\bottomrule
\endlastfoot
Base & --- & --- & 38.0 & 144.9 & 5.120 & 28.24 & 308.7 & 4.336 \\
\ensuremath{\Delta}-model & --- & --- & 2.66 & 36.7 & 0.407 & 4.85 & 178.2 & 0.158 \\
Full & 1e-3 & --- & 1.93 & 13.1 & 0.109 & 8.59 & 130.8 & 0.199 \\
Full & 1e-4 & --- & 1.8 & 16.9 & 0.148 & 6.04 & 127.5 & 0.195 \\
Head & 1e-3 & --- & 13.12 & 56.4 & 1.418 & 9.42 & 210.0 & 0.933 \\
Head & 1e-2 & --- & 5.67 & 35.6 & 0.484 & 6.87 & 172.3 & 0.216 \\
Half & 1e-4 & --- & 3.35 & 24.4 & 0.202 & 4.26 & 142.2 & 0.171 \\
Half & 1e-3 & --- & 5.27 & 21.7 & 0.244 & 5.17 & 122.2 & 0.158 \\
Replay & 1e-4 & --- & 0.6 & 8.4 & 0.086 & 2.59 & 112.6 & 0.107 \\
Replay & 1e-3 & --- & 0.6 & 8.4 & 0.086 & 2.6 & 112.0 & 0.107 \\
L2SP & 1e-3 & 3e-7 & 2.83 & 13.1 & 0.107 & 8.42 & 131.9 & 0.184 \\
L2SP & 1e-3 & 3e-5 & 10.77 & 26.1 & 0.884 & 8.17 & 131.4 & 0.656 \\
L2SP & 1e-4 & 3e-7 & 2.04 & 17.0 & 0.127 & 6.06 & 126.7 & 0.195 \\
L2SP & 1e-4 & 3e-5 & 1.47 & 19.0 & 0.194 & 5.73 & 131.4 & 0.204 \\
\end{longtable}
\endgroup

The crystalline subset contains 285 configurations, excluding the high-energy and Si-only classes; the liquid, quenched and amorphous subset contains 141 configurations. These two subsets account for 426 of the 461 silica hold-out configurations. E: meV/atom; F: meV/Å. Tables S1--S3 therefore describe the specified evaluation subsets rather than every configuration class in the source databases. Stress RMSEs (S) for both silica subsets are reported in GPa.

\subsection{S2 Water simulation outcomes and properties}\label{s2-water-simulation-outcomes-and-properties}

All NPT runs use 256 H\textsubscript{2}O molecules at 300 K and 1 atm, with a target duration of 150 ps. Every failed run in this set triggers the density criterion: the density falls below 50\% of its initial value during box expansion. Completion means survival for the stated duration, not a guarantee of stability at longer times.

\begingroup
\small\setlength{\tabcolsep}{3pt}\renewcommand{\arraystretch}{1.17}
\setlength{\LTcapwidth}{\textwidth}
\begin{longtable}{@{}
  >{\raggedright\arraybackslash}p{(\columnwidth - 12\tabcolsep) * \real{0.1389}}
  >{\raggedright\arraybackslash}p{(\columnwidth - 12\tabcolsep) * \real{0.0855}}
  >{\raggedright\arraybackslash}p{(\columnwidth - 12\tabcolsep) * \real{0.0962}}
  >{\raggedright\arraybackslash}p{(\columnwidth - 12\tabcolsep) * \real{0.1282}}
  >{\raggedright\arraybackslash}p{(\columnwidth - 12\tabcolsep) * \real{0.0962}}
  >{\raggedright\arraybackslash}p{(\columnwidth - 12\tabcolsep) * \real{0.2991}}
  >{\raggedright\arraybackslash}p{(\columnwidth - 12\tabcolsep) * \real{0.1560}}@{}}
\caption[\textbf{Water completion status and liquid properties}]{\textbf{Water completion status and liquid properties}}\label{tab:S4}\\
\toprule
\textbf{Model} & \textbf{\ensuremath{\eta}} & \textbf{\ensuremath{\lambda}} & \textbf{NPT} & \textbf{Failure\newline{} ps} & \textbf{Mean density\newline{} g cm\textsuperscript{\ensuremath{-}3}} & \textbf{D\newline{} 10\textsuperscript{\ensuremath{-}9} m\textsuperscript{2} s\textsuperscript{\ensuremath{-}1}} \\
\midrule
\endfirsthead
\toprule
\textbf{Model} & \textbf{\ensuremath{\eta}} & \textbf{\ensuremath{\lambda}} & \textbf{NPT} & \textbf{Failure\newline{} ps} & \textbf{Mean density\newline{} g cm\textsuperscript{\ensuremath{-}3}} & \textbf{D\newline{} 10\textsuperscript{\ensuremath{-}9} m\textsuperscript{2} s\textsuperscript{\ensuremath{-}1}} \\
\midrule
\endhead
\midrule
\endfoot
\bottomrule
\endlastfoot
Base & --- & --- & Completed & --- & 0.9171 \ensuremath{\pm} 0.0012 & 0.02 \\
\ensuremath{\Delta}-model & --- & --- & Completed & --- & 0.9976 \ensuremath{\pm} 0.0018 & 1.69 \\
Full & 1e-5 & --- & Failed & 1.75 & --- & --- \\
Full & 1e-4 & --- & Failed & 2.25 & --- & --- \\
Full & 1e-3 & --- & Completed & --- & 0.9746 \ensuremath{\pm} 0.0061 & 2.07 \\
Head & 1e-4 & --- & Failed & 0.50 & --- & --- \\
Head & 1e-3 & --- & Failed & 1.25 & --- & --- \\
Head & 1e-2 & --- & Completed & --- & 0.8823 \ensuremath{\pm} 0.0075 & 2.15 \\
Half & 1e-4 & --- & Failed & 1.50 & --- & --- \\
Half & 1e-3 & --- & Failed & 21.00 & --- & --- \\
Replay & 1e-5 & --- & Completed & --- & 1.0394 \ensuremath{\pm} 0.0021 & 2.05 \\
Replay & 1e-4 & --- & Completed & --- & 1.0365 \ensuremath{\pm} 0.0018 & 2.44 \\
Replay & 1e-3 & --- & Completed & --- & 1.0388 \ensuremath{\pm} 0.0013 & 2.27 \\
L2SP & 1e-4 & 3e-7 & Failed & 2.50 & --- & --- \\
L2SP & 1e-4 & 3e-6 & Failed & 2.75 & --- & --- \\
L2SP & 1e-4 & 3e-5 & Failed & 2.25 & --- & --- \\
L2SP & 1e-3 & 3e-7 & Failed & 25.75 & --- & --- \\
L2SP & 1e-3 & 3e-6 & Failed & 17.00 & --- & --- \\
L2SP & 1e-3 & 3e-5 & Failed & 4.50 & --- & --- \\
\end{longtable}
\endgroup

Density is averaged over 100--150 ps; uncertainties are standard errors from five time blocks. D is obtained from oxygen mean-square displacements in separate NVT simulations at 300 K and 0.997 g cm\textsuperscript{\ensuremath{-}3}, using a 5--40 ps lag-time fitting window. Diffusion coefficients are uncorrected for finite size and are reported as point estimates. The experimental comparison values are 0.997 g cm\textsuperscript{\ensuremath{-}3} and 2.41 \ensuremath{\times} 10\textsuperscript{\ensuremath{-}9} m\textsuperscript{2} s\textsuperscript{\ensuremath{-}1}. A dash in a property column denotes no evaluated value following NPT failure, not a failed NVT calculation.

The base model, \ensuremath{\Delta}-model and five fine-tuned settings complete NPT; 12 of 17 fine-tuned settings fail. Completion does not imply accurate density: the surviving Head setting is underdense and the three Replay settings are overdense. Diffusion is evaluated at a common density and therefore does not measure transport at each model's own NPT equilibrium state.

\subsection{S3 Tungsten properties and dislocation calculations}\label{s3-tungsten-properties-and-dislocation-calculations}

The tables separate conventional static properties from the connected dislocation landscape. Model labels include \ensuremath{\eta} and, for L2-SP, \ensuremath{\lambda}. All values use the same property-specific protocol across the tested models.

\begingroup
\small\setlength{\tabcolsep}{3pt}\renewcommand{\arraystretch}{1.17}
\setlength{\LTcapwidth}{\textwidth}
\begin{longtable}{@{}
  >{\raggedright\arraybackslash}p{(\columnwidth - 10\tabcolsep) * \real{0.2137}}
  >{\raggedright\arraybackslash}p{(\columnwidth - 10\tabcolsep) * \real{0.1573}}
  >{\raggedright\arraybackslash}p{(\columnwidth - 10\tabcolsep) * \real{0.1573}}
  >{\raggedright\arraybackslash}p{(\columnwidth - 10\tabcolsep) * \real{0.1573}}
  >{\raggedright\arraybackslash}p{(\columnwidth - 10\tabcolsep) * \real{0.1573}}
  >{\raggedright\arraybackslash}p{(\columnwidth - 10\tabcolsep) * \real{0.1573}}@{}}
\caption[\textbf{Tungsten lattice and elastic properties}]{\textbf{Tungsten lattice and elastic properties}}\label{tab:S5}\\
\toprule
\textbf{Model} & \textbf{a\textsubscript{0}\newline{} Å} & \textbf{B\newline{} GPa} & \textbf{C\textsubscript{11}\newline{} GPa} & \textbf{C\textsubscript{12}\newline{} GPa} & \textbf{C\textsubscript{44}\newline{} GPa} \\
\midrule
\endfirsthead
\toprule
\textbf{Model} & \textbf{a\textsubscript{0}\newline{} Å} & \textbf{B\newline{} GPa} & \textbf{C\textsubscript{11}\newline{} GPa} & \textbf{C\textsubscript{12}\newline{} GPa} & \textbf{C\textsubscript{44}\newline{} GPa} \\
\midrule
\endhead
\midrule
\endfoot
\bottomrule
\endlastfoot
Base & 3.194 & 264 & 335 & 228 & 76 \\
\ensuremath{\Delta}-model & 3.184 & 307 & 514 & 203 & 143 \\
Full, 10\textsuperscript{\ensuremath{-}4} & 3.191 & 319 & 538 & 210 & 148 \\
Full, 10\textsuperscript{\ensuremath{-}3} & 3.193 & 310 & 514 & 209 & 144 \\
Head, 10\textsuperscript{\ensuremath{-}3} & 3.190 & 283 & 409 & 220 & 142 \\
Head, 10\textsuperscript{\ensuremath{-}2} & 3.186 & 287 & 422 & 220 & 147 \\
Half, 10\textsuperscript{\ensuremath{-}4} & 3.192 & 321 & 552 & 205 & 141 \\
Half, 10\textsuperscript{\ensuremath{-}3} & 3.192 & 326 & 563 & 207 & 139 \\
Replay, 10\textsuperscript{\ensuremath{-}4} & 3.190 & 322 & 543 & 211 & 159 \\
Replay, 10\textsuperscript{\ensuremath{-}3} & 3.190 & 321 & 543 & 211 & 159 \\
L2SP, 10\textsuperscript{\ensuremath{-}4}, \ensuremath{\lambda} 10\textsuperscript{\ensuremath{-}5} & 3.190 & 313 & 530 & 204 & 150 \\
L2SP, 10\textsuperscript{\ensuremath{-}4}, \ensuremath{\lambda} 10\textsuperscript{\ensuremath{-}3} & 3.191 & 325 & 540 & 217 & 144 \\
L2SP, 10\textsuperscript{\ensuremath{-}3}, \ensuremath{\lambda} 10\textsuperscript{\ensuremath{-}5} & 3.193 & 303 & 520 & 194 & 147 \\
L2SP, 10\textsuperscript{\ensuremath{-}3}, \ensuremath{\lambda} 10\textsuperscript{\ensuremath{-}3} & 3.189 & 302 & 537 & 184 & 130 \\
\end{longtable}
\endgroup

\begingroup
\small\setlength{\tabcolsep}{3pt}\renewcommand{\arraystretch}{1.17}
\setlength{\LTcapwidth}{\textwidth}
\begin{longtable}{@{}
  >{\raggedright\arraybackslash}p{(\columnwidth - 12\tabcolsep) * \real{0.3205}}
  >{\raggedright\arraybackslash}p{(\columnwidth - 12\tabcolsep) * \real{0.1132}}
  >{\raggedright\arraybackslash}p{(\columnwidth - 12\tabcolsep) * \real{0.1132}}
  >{\raggedright\arraybackslash}p{(\columnwidth - 12\tabcolsep) * \real{0.1132}}
  >{\raggedright\arraybackslash}p{(\columnwidth - 12\tabcolsep) * \real{0.1132}}
  >{\raggedright\arraybackslash}p{(\columnwidth - 12\tabcolsep) * \real{0.1132}}
  >{\raggedright\arraybackslash}p{(\columnwidth - 12\tabcolsep) * \real{0.1132}}@{}}
\caption[\textbf{Tungsten point defects and unstable stacking faults}]{\textbf{Tungsten point defects and unstable stacking faults}}\label{tab:S6}\\
\toprule
\textbf{Model} & \textbf{Vacancy\newline{} eV} & \textbf{SIA \ensuremath{\langle}111\ensuremath{\rangle}\newline{} eV} & \textbf{SIA \ensuremath{\langle}110\ensuremath{\rangle}\newline{} eV} & \textbf{SIA \ensuremath{\langle}100\ensuremath{\rangle}\newline{} eV} & \textbf{\ensuremath{\gamma}us \{110\}\newline{} J m\textsuperscript{\ensuremath{-}2}} & \textbf{\ensuremath{\gamma}us \{112\}\newline{} J m\textsuperscript{\ensuremath{-}2}} \\
\midrule
\endfirsthead
\toprule
\textbf{Model} & \textbf{Vacancy\newline{} eV} & \textbf{SIA \ensuremath{\langle}111\ensuremath{\rangle}\newline{} eV} & \textbf{SIA \ensuremath{\langle}110\ensuremath{\rangle}\newline{} eV} & \textbf{SIA \ensuremath{\langle}100\ensuremath{\rangle}\newline{} eV} & \textbf{\ensuremath{\gamma}us \{110\}\newline{} J m\textsuperscript{\ensuremath{-}2}} & \textbf{\ensuremath{\gamma}us \{112\}\newline{} J m\textsuperscript{\ensuremath{-}2}} \\
\midrule
\endhead
\midrule
\endfoot
\bottomrule
\endlastfoot
Base & 2.85 & 5.34 & 5.72 & 7.29 & 0.94 & 1.08 \\
\ensuremath{\Delta}-model & 3.65 & 11.22 & 11.38 & 12.44 & 1.75 & 1.91 \\
Full, 10\textsuperscript{\ensuremath{-}4} & 3.38 & 11.58 & 11.60 & 12.73 & 1.62 & 1.79 \\
Full, 10\textsuperscript{\ensuremath{-}3} & 3.57 & 11.15 & 11.18 & 12.70 & 1.66 & 1.80 \\
Head, 10\textsuperscript{\ensuremath{-}3} & 3.05 & 7.75 & 8.61 & 9.62 & 1.29 & 1.45 \\
Head, 10\textsuperscript{\ensuremath{-}2} & 3.08 & 7.86 & 8.82 & 9.64 & 1.30 & 1.45 \\
Half, 10\textsuperscript{\ensuremath{-}4} & 3.68 & 10.75 & 11.11 & 11.84 & 1.58 & 1.75 \\
Half, 10\textsuperscript{\ensuremath{-}3} & 3.73 & 10.49 & 10.86 & 11.62 & 1.64 & 1.80 \\
Replay, 10\textsuperscript{\ensuremath{-}4} & 3.52 & 11.50 & 11.63 & 12.44 & 1.62 & 1.78 \\
Replay, 10\textsuperscript{\ensuremath{-}3} & 3.53 & 11.49 & 11.62 & 12.43 & 1.62 & 1.79 \\
L2SP, 10\textsuperscript{\ensuremath{-}4}, \ensuremath{\lambda} 10\textsuperscript{\ensuremath{-}5} & 3.43 & 11.63 & 11.75 & 12.86 & 1.64 & 1.80 \\
L2SP, 10\textsuperscript{\ensuremath{-}4}, \ensuremath{\lambda} 10\textsuperscript{\ensuremath{-}3} & 3.29 & 11.41 & 11.53 & 12.72 & 1.63 & 1.81 \\
L2SP, 10\textsuperscript{\ensuremath{-}3}, \ensuremath{\lambda} 10\textsuperscript{\ensuremath{-}5} & 3.49 & 11.58 & 11.69 & 12.88 & 1.62 & 1.78 \\
L2SP, 10\textsuperscript{\ensuremath{-}3}, \ensuremath{\lambda} 10\textsuperscript{\ensuremath{-}3} & 3.75 & 10.87 & 11.03 & 12.13 & 1.67 & 1.83 \\
\end{longtable}
\endgroup

Point defects use fixed-volume 4 \ensuremath{\times} 4 \ensuremath{\times} 4 supercells with 128 \ensuremath{\pm} 1 atoms and atomic relaxation to 0.01 eV Å\textsuperscript{\ensuremath{-}1}. The stacking-fault energies are maxima of relaxed \ensuremath{\langle}111\ensuremath{\rangle} \ensuremath{\gamma}-lines on the stated planes, sampled at nine shifts in 12-layer tilted periodic cells; relaxation is restricted to the plane normal with a 0.05 eV Å\textsuperscript{\ensuremath{-}1} force tolerance.

\begingroup
\small\setlength{\tabcolsep}{3pt}\renewcommand{\arraystretch}{1.17}
\setlength{\LTcapwidth}{\textwidth}
\begin{longtable}{@{}
  >{\raggedright\arraybackslash}p{(\columnwidth - 12\tabcolsep) * \real{0.2521}}
  >{\raggedright\arraybackslash}p{(\columnwidth - 12\tabcolsep) * \real{0.1368}}
  >{\raggedright\arraybackslash}p{(\columnwidth - 12\tabcolsep) * \real{0.1389}}
  >{\raggedright\arraybackslash}p{(\columnwidth - 12\tabcolsep) * \real{0.1389}}
  >{\raggedright\arraybackslash}p{(\columnwidth - 12\tabcolsep) * \real{0.1410}}
  >{\raggedright\arraybackslash}p{(\columnwidth - 12\tabcolsep) * \real{0.0962}}
  >{\raggedright\arraybackslash}p{(\columnwidth - 12\tabcolsep) * \real{0.0962}}@{}}
\caption[\textbf{Tungsten dislocation paths and line-scale energetics}]{\textbf{Tungsten dislocation paths and line-scale energetics}}\label{tab:S7}\\
\toprule
\textbf{Model} & \textbf{Peierls\newline{} meV/b} & \textbf{Hard--easy\newline{} cylinder\newline{} (meV/b)} & \textbf{Hard--easy\newline{} quadrupole\newline{} (meV/b)} & \textbf{NEB steps\newline{} (converged)} & \textbf{\ensuremath{\Gamma}\newline{} eV/Å} & \textbf{$\Delta H_{\mathrm{kp}}(0)$\newline{} eV} \\
\midrule
\endfirsthead
\toprule
\textbf{Model} & \textbf{Peierls\newline{} meV/b} & \textbf{Hard--easy\newline{} cylinder\newline{} (meV/b)} & \textbf{Hard--easy\newline{} quadrupole\newline{} (meV/b)} & \textbf{NEB steps\newline{} (converged)} & \textbf{\ensuremath{\Gamma}\newline{} eV/Å} & \textbf{$\Delta H_{\mathrm{kp}}(0)$\newline{} eV} \\
\midrule
\endhead
\midrule
\endfoot
\bottomrule
\endlastfoot
Base & --- (profile negative) & 52‡ & 96‡ & 113 (yes) & --- & --- \\
\ensuremath{\Delta}-model & 103.5 & 132 & 129 & 31 (yes) & 5.32 & 1.69 \\
Full, 10\textsuperscript{\ensuremath{-}4} & 71.7 & 171 & 163 & 31 (yes) & 6.29 & 1.81 \\
Full, 10\textsuperscript{\ensuremath{-}3} & 78.5 & 145 & 132 & 35 (yes) & 6.32 & 1.79 \\
Head, 10\textsuperscript{\ensuremath{-}3} & --- (not converged) & 72 & 87 & 621 (no) & 6.12 & --- \\
Head, 10\textsuperscript{\ensuremath{-}2} & --- (not converged) & 94 & 94 & 1200 (no) & 6.34 & --- \\
Half, 10\textsuperscript{\ensuremath{-}4} & 72.0 & 211 & 206 & 37 (yes) & 4.98 & 1.51 \\
Half, 10\textsuperscript{\ensuremath{-}3} & 70.5 & 218 & 210 & 37 (yes) & 5.33 & 1.56 \\
Replay, 10\textsuperscript{\ensuremath{-}4} & 68.2 & 195 & 167 & 39 (yes) & 5.97 & 1.62 \\
Replay, 10\textsuperscript{\ensuremath{-}3} & 68.4 & 195 & 167 & 39 (yes) & 5.98 & 1.62 \\
L2SP, 10\textsuperscript{\ensuremath{-}4}, \ensuremath{\lambda} 10\textsuperscript{\ensuremath{-}5} & 74.2 & 181 & 167 & 31 (yes) & 6.15 & 1.82 \\
L2SP, 10\textsuperscript{\ensuremath{-}4}, \ensuremath{\lambda} 10\textsuperscript{\ensuremath{-}3} & 70.4 & 168 & 156 & 31 (yes) & 5.80 & 1.68 \\
L2SP, 10\textsuperscript{\ensuremath{-}3}, \ensuremath{\lambda} 10\textsuperscript{\ensuremath{-}5} & 62.9 & 130 & 105 & 33 (yes) & 6.72 & 1.62 \\
L2SP, 10\textsuperscript{\ensuremath{-}3}, \ensuremath{\lambda} 10\textsuperscript{\ensuremath{-}3} & 80.6 & 166 & 167 & 39 (yes) & 5.75 & 1.60 \\
\end{longtable}
\endgroup

We use climbing-image NEB \cite{henkelman2000cineb} with 11 images in cylinders of radius 45 Å, periodic along the line, with atoms beyond 35 Å fixed, at least 30 Å of lateral vacuum, and a force tolerance of 0.03 eV Å\textsuperscript{\ensuremath{-}1}. Mobile atoms are farther from transverse periodic images than the effective receptive field of every model. The hard core is generated by reversing the easy-core displacement field; hard--easy energy differences are obtained from separate relaxations and reported per Burgers vector of line length. A converged band and a physically meaningful barrier are separate requirements: the base-model band converges but falls below its metastable compact easy core. Neither Head setting converges in the path calculations, so no Peierls barrier or derived kink-pair enthalpy is assigned. Their hard--easy differences remain available from the separate core calculations.

The quadrupole results are a geometry validation using the 135-atom periodic quadrupole geometry represented in the dislocation dataset \cite{ref18} and used in the DFT benchmark \cite{ref32}, with the cell tilt relaxed to zero shear stress. The hard-core columns are constrained to remain coplanar because the hard core is not locally stable in this cell, as in DFT. Across the 13 adapted models, excluding Base, the two geometries differ by 12.3 meV/b on average in absolute value and by at most 28 meV/b. The Spearman rank correlation is \ensuremath{\rho} = 0.95, calculated from the tabulated values. Against the DFT reference of 129 meV/b, the mean absolute errors are 45.0 meV/b for cylinders and 36.5 meV/b for quadrupoles. The \ensuremath{\Delta}-model is within 3 meV/b of the reference in both geometries. All other dislocation quantities in this table use cylinders, which accommodate the bent lines required for line-tension calculations.

‡ Base values are energy differences between the specified hard- and easy-core configurations. The compact easy core is metastable for this model, so these values do not represent excitation energies from its lowest-energy core. An em dash indicates that a physically meaningful value is not assigned; the reason is specified where applicable.

Line tensions are calculated by constrained bow-out following Dezerald et al. \cite{ref27}, using 30 Å-radius screw-dislocation cylinders of length 2b containing 1,006 atoms. All models use a\textsubscript{0} = 3.1838 Å, obtained from a bulk fit with MACE-MPA-0. Outer atoms are fixed. Three atomic columns near the core in slab A are displaced by increments of the anisotropic elastic displacement field corresponding to $\delta L_{\mathrm{P}}$, while the corresponding columns in slab B are held at their relaxed positions; all other mobile atoms are relaxed with FIRE to 0.02 eV Å\textsuperscript{\ensuremath{-}1}. The dimensionless displacement fractions are \ensuremath{\delta} = 0.02, 0.04, 0.06 and 0.08, where $L_{\mathrm{P}}$ is the period of the Peierls potential. The bending energy is $\Delta E_{\mathrm{LT}}(\delta) = E(\delta,0) - [E(\delta,\delta) + E(0,0)]/2$, subtracting the contribution associated with uniform translation of both slabs. \ensuremath{\Gamma} is fitted from $\Delta E_{\mathrm{LT}} = (\Gamma/b)(\Delta Y)^2$. The displacement difference \ensuremath{\Delta}Y is measured by fitting each slab's actual atomic displacements to the elastic displacement field, rather than using the imposed $\delta L_{\mathrm{P}}$. Relaxation partially straightens the line, making this distinction essential. The fits give R\textsuperscript{2} = 0.982--0.998, and omitting the largest displacement leaves \ensuremath{\Gamma} essentially unchanged.

Kink-pair enthalpies are obtained from the discrete line-tension model $H = \sum_n [V_{\mathrm{P}}(Y_n) - \sigma b^2Y_n] + \sum_n [\Gamma/(2b)](Y_{n+1}-Y_n)^2$, with segments of length b. Each model uses its own \ensuremath{\Gamma} and NEB profile. The eleven NEB points are treated as equally spaced in Y/$L_{\mathrm{P}}$ and interpolated with a periodic cubic spline; this is an approximation and differs from the rigid-column potential used in the reference formulation. At zero stress, a 400-segment chain with fixed end boundaries is used to calculate a single-kink energy $E_{\mathrm{k}}$, and $\Delta H_{\mathrm{kp}}(0) = 2E_{\mathrm{k}}$. Stress-dependent calculations use a 360-segment chain and Newton saddle-point searches continued from high to low stress. Kink widths follow the tangent construction in Dezerald et al. \cite{ref27}. As an implementation check, a cosine potential with an 85 meV/b barrier and \ensuremath{\Gamma} = 3.89 eV/Å reproduces the reference tungsten values approximately: $\Delta H_{\mathrm{kp}}(0)$ = 1.5--1.6 eV, Peierls stress 2.2--2.4 GPa and kink width 15.6b. The kink-pair enthalpy is derived from \ensuremath{\Gamma} and the Peierls profile and is not an independent validation. The comparison values used here are 70--105 meV/b for the Peierls barrier, 129 meV/b for the hard--easy difference, 3.89 eV/Å for \ensuremath{\Gamma} and 1.54 eV for the DFT-parameterized kink-pair enthalpy.

The short-range test uses a 2,000-atom NVE cascade with a 300 eV recoil along \ensuremath{\langle}135\ensuremath{\rangle}, a 0.15 fs timestep and 10 ps duration. All adapted models complete the test, with total-energy changes within 0.08 meV/atom and one or two remaining Frenkel pairs. This establishes completion under the stated protocol, rather than a ranking of cascade accuracy.

\subsection{S4 Silica equations of state and phase behavior}\label{s4-silica-equations-of-state-and-phase-behavior}

EOS accuracy is summarized per model over five polymorphs: \ensuremath{\alpha}-quartz, coesite, stishovite, \ensuremath{\alpha}-cristobalite and tridymite. This retains the setting dependence without reproducing every fit coefficient. V\textsubscript{0}, relative minimum energy \ensuremath{\Delta}E\textsubscript{0} and B\textsubscript{0} come from third-order Birch--Murnaghan fits; \ensuremath{\Delta}E\textsubscript{0} is referenced to \ensuremath{\alpha}-quartz for the same model.

\begingroup
\small\setlength{\tabcolsep}{3pt}\renewcommand{\arraystretch}{1.17}
\setlength{\LTcapwidth}{\textwidth}
\begin{longtable}{@{}
  >{\raggedright\arraybackslash}p{(\columnwidth - 8\tabcolsep) * \real{0.3205}}
  >{\raggedright\arraybackslash}p{(\columnwidth - 8\tabcolsep) * \real{0.1699}}
  >{\raggedright\arraybackslash}p{(\columnwidth - 8\tabcolsep) * \real{0.1699}}
  >{\raggedright\arraybackslash}p{(\columnwidth - 8\tabcolsep) * \real{0.1699}}
  >{\raggedright\arraybackslash}p{(\columnwidth - 8\tabcolsep) * \real{0.1699}}@{}}
\caption[\textbf{Silica EOS errors and calculation validity}]{\textbf{Silica EOS errors and calculation validity}}\label{tab:S8}\\
\toprule
\textbf{Model} & \textbf{MAE V\textsubscript{0}\newline{} Å\textsuperscript{3}/atom} & \textbf{MAE \ensuremath{\Delta}E\textsubscript{0}\newline{} meV/atom} & \textbf{MAE B\textsubscript{0}\newline{} GPa} & \textbf{EOS status} \\
\midrule
\endfirsthead
\toprule
\textbf{Model} & \textbf{MAE V\textsubscript{0}\newline{} Å\textsuperscript{3}/atom} & \textbf{MAE \ensuremath{\Delta}E\textsubscript{0}\newline{} meV/atom} & \textbf{MAE B\textsubscript{0}\newline{} GPa} & \textbf{EOS status} \\
\midrule
\endhead
\midrule
\endfoot
\bottomrule
\endlastfoot
Base & --- & --- & --- & Outside window \\
\ensuremath{\Delta}-model & 0.062 & 1.40 & 4.92 & Valid \\
Full 10\textsuperscript{\ensuremath{-}4} & 0.018 & 2.28 & 3.34 & Valid \\
Full 10\textsuperscript{\ensuremath{-}3} & 0.034 & 1.30 & 2.28 & Valid \\
Head 10\textsuperscript{\ensuremath{-}3} & --- & --- & --- & Outside window \\
Head 10\textsuperscript{\ensuremath{-}2} & 0.112 & 5.35 & 4.08 & Valid \\
Half 10\textsuperscript{\ensuremath{-}4} & 0.080 & 2.77 & 2.94 & Valid \\
Half 10\textsuperscript{\ensuremath{-}3} & --- & --- & --- & Failed relaxation \\
Replay 10\textsuperscript{\ensuremath{-}4} & 0.018 & 0.27 & 1.96 & Valid \\
Replay 10\textsuperscript{\ensuremath{-}3} & 0.018 & 0.22 & 1.96 & Valid \\
L2SP 10\textsuperscript{\ensuremath{-}4} \ensuremath{\lambda} 3\ensuremath{\times}10\textsuperscript{\ensuremath{-}7} & 0.022 & 3.50 & 3.18 & Valid \\
L2SP 10\textsuperscript{\ensuremath{-}4} \ensuremath{\lambda} 3\ensuremath{\times}10\textsuperscript{\ensuremath{-}5} & 0.012 & 2.00 & 3.28 & Valid \\
L2SP 10\textsuperscript{\ensuremath{-}3} \ensuremath{\lambda} 3\ensuremath{\times}10\textsuperscript{\ensuremath{-}7} & 0.032 & 3.13 & 3.32 & Valid \\
L2SP 10\textsuperscript{\ensuremath{-}3} \ensuremath{\lambda} 3\ensuremath{\times}10\textsuperscript{\ensuremath{-}5} & 0.364 & 7.05 & 3.86 & Valid \\
\end{longtable}
\endgroup

Errors are calculated from the tabulated fit parameters and rounded for display; their precision is limited by those inputs. \ensuremath{\Delta}E\textsubscript{0} errors exclude \ensuremath{\alpha}-quartz, whose value is zero by definition. A setting is valid only if all required fits have minima inside their sampled windows and no catastrophic relaxed configuration is reported. The base model and Head at 10\textsuperscript{\ensuremath{-}3} have extrapolated minima for the two low-density frameworks. Half at 10\textsuperscript{\ensuremath{-}3} has a failed compressed-stishovite relaxation in the original EOS test. These settings are excluded from aggregate EOS errors; diagnostic fits do not restore validity.

The small EOS errors of several fine-tuned settings demonstrate that the property comparison does not select a universal accuracy winner. The validity flags retain the distinction between an inaccurate but valid result and a failed or extrapolated calculation.

\begingroup
\small\setlength{\tabcolsep}{3pt}\renewcommand{\arraystretch}{1.17}
\setlength{\LTcapwidth}{\textwidth}
\begin{longtable}{@{}
  >{\raggedright\arraybackslash}p{(\columnwidth - 6\tabcolsep) * \real{0.3205}}
  >{\raggedright\arraybackslash}p{(\columnwidth - 6\tabcolsep) * \real{0.2265}}
  >{\raggedright\arraybackslash}p{(\columnwidth - 6\tabcolsep) * \real{0.2265}}
  >{\raggedright\arraybackslash}p{(\columnwidth - 6\tabcolsep) * \real{0.2265}}@{}}
\caption[\textbf{Silica phase boundaries and quartz transition temperatures}]{\textbf{Silica phase boundaries and quartz transition temperatures}}\label{tab:S9}\\
\toprule
\textbf{Model} & \textbf{Quartz--coesite\newline{} P\textsubscript{1000} / bias / MAE\newline{} (GPa)} & \textbf{Coesite--stishovite\newline{} P\textsubscript{1000} / bias / MAE\newline{} (GPa)} & \textbf{Quartz \ensuremath{\alpha}--\ensuremath{\beta}\newline{} $T_{\mathrm{c}}$ \ensuremath{\pm} 1\ensuremath{\sigma} (K)} \\
\midrule
\endfirsthead
\toprule
\textbf{Model} & \textbf{Quartz--coesite\newline{} P\textsubscript{1000} / bias / MAE\newline{} (GPa)} & \textbf{Coesite--stishovite\newline{} P\textsubscript{1000} / bias / MAE\newline{} (GPa)} & \textbf{Quartz \ensuremath{\alpha}--\ensuremath{\beta}\newline{} $T_{\mathrm{c}}$ \ensuremath{\pm} 1\ensuremath{\sigma} (K)} \\
\midrule
\endhead
\midrule
\endfoot
\bottomrule
\endlastfoot
Base & 4.75 / +2.010 / 2.010 & 10.03 / +2.073 / 2.073 & \ensuremath{\alpha}--\ensuremath{\beta} transition not observed \\
\ensuremath{\Delta}-model & 2.08 / -0.633 / 0.633 & 8.08 / +0.114 / 0.114 & 786.6 \ensuremath{\pm} 82.2 \\
Full, 10\textsuperscript{\ensuremath{-}4} & 2.62 / -0.123 / 0.123 & 8.18 / +0.228 / 0.228 & 716.1 \ensuremath{\pm} 64.4 \\
Full, 10\textsuperscript{\ensuremath{-}3} & 2.90 / +0.153 / 0.153 & 7.88 / -0.075 / 0.075 & 828.5 \ensuremath{\pm} 48.7 \\
Head, 10\textsuperscript{\ensuremath{-}3} & 0.80 / -1.938 / 1.938 & 7.75 / -0.190 / 0.190 & 776.8 \ensuremath{\pm} 41.5 \\
Head, 10\textsuperscript{\ensuremath{-}2} & 2.12 / -0.612 / 0.612 & 7.95 / +0.012 / 0.021 & 708.5 \ensuremath{\pm} 48.3 \\
Half, 10\textsuperscript{\ensuremath{-}4} & 3.28 / +0.553 / 0.553 & 7.68 / -0.284 / 0.284 & 868.5 \ensuremath{\pm} 106.2 \\
Half, 10\textsuperscript{\ensuremath{-}3} & 1.80 / -0.922 / 0.922 & 8.20 / +0.239 / 0.239 & 856.8 \ensuremath{\pm} 25.6 \\
Replay, 10\textsuperscript{\ensuremath{-}4} & 2.55 / -0.177 / 0.177 & 8.00 / +0.053 / 0.053 & 827.9 \ensuremath{\pm} 58.0 \\
Replay, 10\textsuperscript{\ensuremath{-}3} & 2.55 / -0.177 / 0.177 & 8.00 / +0.060 / 0.060 & 710.9 \ensuremath{\pm} 98.6 \\
L2SP, 10\textsuperscript{\ensuremath{-}4}, 3\ensuremath{\times}10\textsuperscript{\ensuremath{-}7} & 2.83 / +0.090 / 0.098 & 7.62 / -0.320 / 0.320 & 776.6 \ensuremath{\pm} 28.6 \\
L2SP, 10\textsuperscript{\ensuremath{-}4}, 3\ensuremath{\times}10\textsuperscript{\ensuremath{-}5} & 2.65 / -0.107 / 0.107 & 7.88 / -0.072 / 0.072 & 765.0 \ensuremath{\pm} 106.2 \\
L2SP, 10\textsuperscript{\ensuremath{-}3}, 3\ensuremath{\times}10\textsuperscript{\ensuremath{-}7} & 3.08 / +0.346 / 0.346 & 8.35 / +0.391 / 0.391 & 833.8 \ensuremath{\pm} 36.0 \\
L2SP, 10\textsuperscript{\ensuremath{-}3}, 3\ensuremath{\times}10\textsuperscript{\ensuremath{-}5} & 2.45 / -0.256 / 0.256 & 7.73 / -0.227 / 0.227 & 879.1 \ensuremath{\pm} 25.6 \\
Experiment & \ensuremath{\approx}2.7 / 0 / 0 & \ensuremath{\approx}8.0 / 0 / 0 & 846 \\
\end{longtable}
\endgroup

The high-pressure phase boundaries are obtained from QHA free-energy crossings using the phonon settings specified in Methods. Base \ensuremath{\alpha}-quartz has imaginary frequencies of approximately \ensuremath{\mathord{-}}0.5 to \ensuremath{\mathord{-}}1.7 THz at q points commensurate with the supercell. These are not merely interpolation artefacts. Phonopy omits imaginary modes when evaluating thermodynamic quantities, so the reported Base quartz free energy lacks their contributions. The Base quartz--coesite curve and its pressure-deviation statistics are retained as diagnostics and should not be interpreted as validated equilibrium QHA predictions. The direction and magnitude of the resulting phase-boundary bias have not been established. Commensurate-q stability checks remain incomplete for the adapted models, so their phase-boundary results remain subject to this verification. These limitations do not apply to the separate quartz \ensuremath{\alpha}--\ensuremath{\beta} estimates, which use finite-time NPT structural sampling rather than QHA free-energy crossings.

Quartz simulations use 576 atoms and 50 ps per sampled temperature, discarding the first 10 ps. The c/a values from \ensuremath{\alpha}-started runs are fitted to $c_0 + sT + A[\max(T_{\mathrm{c}} - T, 0)]^{2/3}$, weighted by the per-point standard errors of c/a with absolute\_sigma enabled. The reported 1\ensuremath{\sigma} standard errors of $T_{\mathrm{c}}$ are the square roots of the corresponding fit-covariance diagonal entries, not confidence intervals. Free-exponent fits provide a sensitivity check only. Full at \ensuremath{\eta} = 10\textsuperscript{\ensuremath{-}4} and Replay at \ensuremath{\eta} = 10\textsuperscript{\ensuremath{-}3} each use 12 \ensuremath{\alpha}-started points over 600--925 K and give 716.1 \ensuremath{\pm} 64.4 and 710.9 \ensuremath{\pm} 98.6 K, respectively. Other runs sample temperatures within 400--925 K; four models additionally have \ensuremath{\beta}-started runs. All thirteen adapted models have fitted transition temperatures. No \ensuremath{\alpha}--\ensuremath{\beta} transition is observed for Base over the simulated temperature range: its c/a amplitude is only 2.4\ensuremath{\times}10\textsuperscript{\ensuremath{-}3} and its fitted $T_{\mathrm{c}}$ standard error is 970.3 K.

Table~\ref{tab:S9} reports, in each pressure cell, P\textsubscript{1000} / mean signed deviation / mean absolute error, all in GPa. For each model, deviations are $P_{\mathrm{model}}(T) - P_{\mathrm{ref}}(T)$. Quartz--coesite uses eight experimental temperatures from 623 to 1273 K measured by Bohlen and Boettcher \cite{ref34b}, with model pressures interpolated linearly in temperature between the supplied 50 K samples. Coesite--stishovite uses eleven equally weighted temperatures from 700 to 1200 K at 50 K intervals against a linear approximation to the thermodynamic boundary of Akaogi et al. \cite{ref35}, which connects 7.19 GPa at 700 K and 8.45 GPa at 1200 K. Zhang et al. report an independent in situ X-ray diffraction study of this boundary \cite{ref36}. The underlying phase-boundary curves retain the lower grid point on a 0.025 GPa pressure grid. P\textsubscript{1000} for quartz--coesite additionally uses interpolation between pressure-grid points; coesite--stishovite retains the grid value. Figure 7b,c first averages signed deviations over these temperatures for each setting and then averages settings equally within each method; horizontal ranges show the minimum and maximum setting values. Figure 7d similarly reports the mean and range of fitted $T_{\mathrm{c}}$ central values. These ranges are not fit uncertainties or confidence intervals. L2-SP small and large denote \ensuremath{\lambda} = 3\ensuremath{\times}10\textsuperscript{\ensuremath{-}7} and 3\ensuremath{\times}10\textsuperscript{\ensuremath{-}5}.

\begin{figure}[!tbp]
\centering
\includegraphics[width=\linewidth,height=.72\textheight,keepaspectratio]{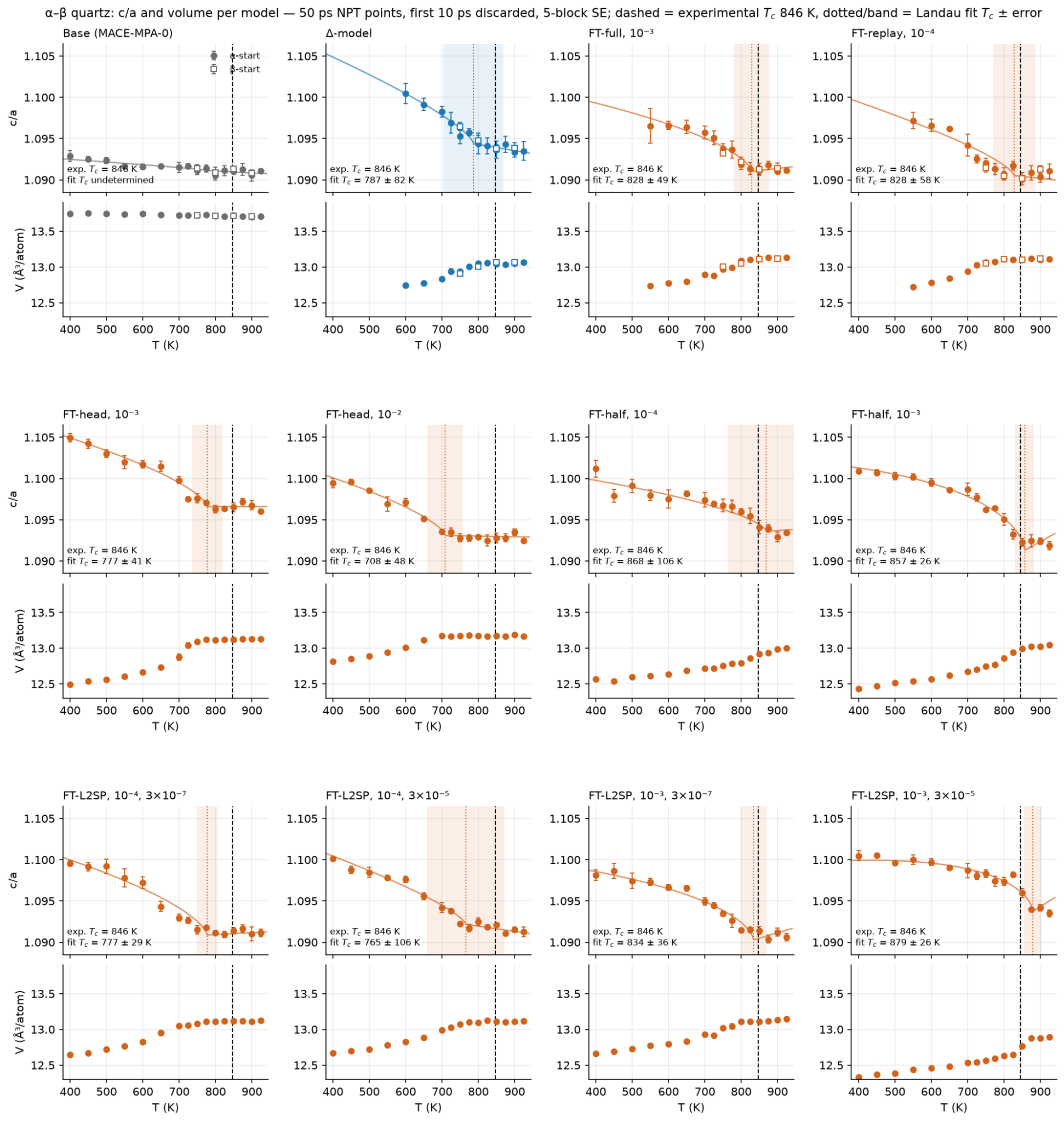}
\caption[\textbf{Quartz structural sampling and transition fits.}]{\textbf{Quartz structural sampling and transition fits.} Upper panels show c/a and lower panels the volume per atom. Error bars are five-block standard errors. Filled circles and open squares denote \ensuremath{\alpha}-started and \ensuremath{\beta}-started trajectories. Dashed lines mark 846 K; dotted lines and shaded bands show fitted transition temperatures and their uncertainties. The panels show Base and 11 adapted settings. Table~\ref{tab:S9} also reports Full at $\eta=10^{-4}$ and Replay at $\eta=10^{-3}$. The base model has no resolved \ensuremath{\alpha}--\ensuremath{\beta} transition.}
\label{fig:S1}
\end{figure}

\subsection{S5 Training coverage and parameter changes}\label{s5-training-coverage-and-parameter-changes}

The water training set spans densities of 0.899--1.062 g cm\textsuperscript{\ensuremath{-}3}, with a median of 1.003 g cm\textsuperscript{\ensuremath{-}3}. Only 10 of 115 training configurations lie below 0.95 g cm\textsuperscript{\ensuremath{-}3} and four below 0.92 g cm\textsuperscript{\ensuremath{-}3}. The hold-out interval is 0.914--1.049 g cm\textsuperscript{\ensuremath{-}3}. The failed NPT runs terminate at densities of 0.209--0.493 g cm\textsuperscript{\ensuremath{-}3}, below the training range. This establishes a departure from the sampled density range, without identifying the cause of expansion or exhaustively characterizing local structural coverage.

Parameter changes are evaluated relative to the corresponding initialized model. The element-subset initialization is reconstructed before subtraction; frozen blocks in Head models match this reference to machine precision. Reported values are Euclidean norms of parameter differences, excluding buffers such as atomic reference energies, scale/shift values and masks. Embedding combines node and radial embeddings; each layer combines its interaction and product blocks. Block norms combine in quadrature, not by addition.

\begingroup
\small\setlength{\tabcolsep}{3pt}\renewcommand{\arraystretch}{1.17}
\setlength{\LTcapwidth}{\textwidth}
\begin{longtable}{@{}
  >{\raggedright\arraybackslash}p{(\columnwidth - 12\tabcolsep) * \real{0.1068}}
  >{\raggedright\arraybackslash}p{(\columnwidth - 12\tabcolsep) * \real{0.2350}}
  >{\raggedright\arraybackslash}p{(\columnwidth - 12\tabcolsep) * \real{0.1389}}
  >{\raggedright\arraybackslash}p{(\columnwidth - 12\tabcolsep) * \real{0.1282}}
  >{\raggedright\arraybackslash}p{(\columnwidth - 12\tabcolsep) * \real{0.1282}}
  >{\raggedright\arraybackslash}p{(\columnwidth - 12\tabcolsep) * \real{0.1282}}
  >{\raggedright\arraybackslash}p{(\columnwidth - 12\tabcolsep) * \real{0.1346}}@{}}
\caption[\textbf{Block-resolved parameter displacement at \ensuremath{\eta} = 10\textsuperscript{\ensuremath{-}3}}]{\textbf{Block-resolved parameter displacement at \ensuremath{\eta} = 10\textsuperscript{\ensuremath{-}3}}}\label{tab:S10}\\
\toprule
\textbf{System} & \textbf{Strategy} & \textbf{Embedding} & \textbf{Layer 1} & \textbf{Layer 2} & \textbf{Readout} & \textbf{Total} \\
\midrule
\endfirsthead
\toprule
\textbf{System} & \textbf{Strategy} & \textbf{Embedding} & \textbf{Layer 1} & \textbf{Layer 2} & \textbf{Readout} & \textbf{Total} \\
\midrule
\endhead
\midrule
\endfoot
\bottomrule
\endlastfoot
water & Full & 0.27 & 25.2 & 45.6 & 1.9 & 52.1 \\
water & Head & 0.00 & 0.0 & 0.0 & 39.6 & 39.6 \\
water & Half & 0.00 & 0.0 & 54.3 & 2.6 & 54.4 \\
water & Replay* & 0.25 & 56.1 & 83.2 & 2.0 & 100.3 \\
water & L2SP \ensuremath{\lambda}=3e-5 & 0.35 & 8.1 & 9.0 & 1.3 & 12.2 \\
water & L2SP \ensuremath{\lambda}=3e-7 & 0.27 & 21.2 & 34.0 & 1.8 & 40.1 \\
SiO\textsubscript{2} & Full & 1.02 & 51.2 & 96.4 & 7.3 & 109.4 \\
SiO\textsubscript{2} & Head & 0.00 & 0.0 & 0.0 & 86.1 & 86.1 \\
SiO\textsubscript{2} & Half & 0.00 & 0.0 & 135.3 & 26.4 & 137.9 \\
SiO\textsubscript{2} & Replay* & 0.28 & 30.6 & 51.3 & 2.7 & 59.8 \\
SiO\textsubscript{2} & L2SP \ensuremath{\lambda}=3e-5 & 1.54 & 24.3 & 23.2 & 4.7 & 33.9 \\
SiO\textsubscript{2} & L2SP \ensuremath{\lambda}=3e-7 & 1.02 & 47.8 & 76.9 & 7.2 & 90.9 \\
W & Full & 0.75 & 77.9 & 54.1 & 6.5 & 95.1 \\
W & Head & 0.00 & 0.0 & 0.0 & 82.5 & 82.5 \\
W & Half & 0.00 & 0.0 & 48.0 & 5.6 & 48.3 \\
W & Replay* & 0.11 & 26.6 & 17.7 & 3.1 & 32.1 \\
W & L2SP \ensuremath{\lambda}=1e-3 & 0.83 & 5.3 & 4.6 & 0.6 & 7.1 \\
W & L2SP \ensuremath{\lambda}=1e-5 & 0.50 & 21.1 & 18.1 & 2.8 & 27.9 \\
\end{longtable}
\endgroup

Replay* includes target-element rows and shared weights to make the compared parameter set more closely matched to the element-pruned models. L2-SP coefficients are shown explicitly. These are absolute parameter norms, not normalized distances between potential-energy surfaces.

Head concentrates all updates in the readouts in each material. Half concentrates updates in the final layer and readouts, but its final-layer displacement exceeds Full only for water and silica, not tungsten. The material-resolved values therefore qualify the cross-material average. Stronger L2-SP reduces displacement, while Table~\ref{tab:S4} shows that this does not ensure completion of water NPT dynamics. These comparisons describe parameter redistribution; they do not establish a causal link between a specific block update and failure.

\subsection{S6 Numerical basis of the overall evaluation}\label{s6-numerical-basis-of-the-overall-evaluation}

Strategy-level errors are arithmetic means of absolute errors over valid evaluated settings, with equal weight per setting and per included property component or phase. Counts are reported separately from errors. No property error is assigned to failed or unperformed calculations. In particular, the NPT screen and subsequent NVT diffusion accuracy are separate outcomes.

\begingroup
\small\setlength{\tabcolsep}{3pt}\renewcommand{\arraystretch}{1.17}
\setlength{\LTcapwidth}{\textwidth}
\begin{longtable}{@{}
  >{\raggedright\arraybackslash}p{(\columnwidth - 16\tabcolsep) * \real{0.24}}
  >{\raggedright\arraybackslash}p{(\columnwidth - 16\tabcolsep) * \real{0.14}}
  >{\raggedright\arraybackslash}p{(\columnwidth - 16\tabcolsep) * \real{0.065}}
  >{\raggedright\arraybackslash}p{(\columnwidth - 16\tabcolsep) * \real{0.078}}
  >{\raggedright\arraybackslash}p{(\columnwidth - 16\tabcolsep) * \real{0.081}}
  >{\raggedright\arraybackslash}p{(\columnwidth - 16\tabcolsep) * \real{0.085}}
  >{\raggedright\arraybackslash}p{(\columnwidth - 16\tabcolsep) * \real{0.105}}
  >{\raggedright\arraybackslash}p{(\columnwidth - 16\tabcolsep) * \real{0.103}}
  >{\raggedright\arraybackslash}p{(\columnwidth - 16\tabcolsep) * \real{0.103}}@{}}
\caption[\textbf{Strategy-level errors underlying the overall comparison}]{\textbf{Strategy-level errors underlying the overall comparison}}\label{tab:S11}\\
\toprule
\textbf{Property} & \textbf{Error unit} & \textbf{\ensuremath{\Delta}} & \textbf{Full} & \textbf{Half} & \textbf{Head} & \textbf{Replay} & \textbf{L2-SP\newline{} small} & \textbf{L2-SP\newline{} large} \\
\midrule
\endfirsthead
\toprule
\textbf{Property} & \textbf{Error unit} & \textbf{\ensuremath{\Delta}} & \textbf{Full} & \textbf{Half} & \textbf{Head} & \textbf{Replay} & \textbf{L2-SP\newline{} small} & \textbf{L2-SP\newline{} large} \\
\midrule
\endhead
\midrule
\endfoot
\bottomrule
\endlastfoot
Water Density & \% & 0.06 & 2.25 & --- & 11.50 & 4.14 & --- & --- \\
Water Diffusion & \% & 29.9 & 14.1 & --- & 10.8 & 7.3 & --- & --- \\
W Elastic tensor & \% & 2.42 & 3.97 & 6.50 & 18.45 & 5.38 & 1.46 & 5.28 \\
W Point defects & \% & 6.04 & 5.10 & 4.00 & 12.61 & 6.37 & 6.39 & 4.61 \\
W Stacking faults & \% & 2.33 & 0.15 & 0.75 & 18.32 & 0.30 & 0.15 & 0.00 \\
W Peierls barrier & Outside interval\newline{} meV/b & 0.00 & 0.00 & 0.00 & --- & 1.70 & 3.55 & 0.00 \\
W Hard--easy core \ensuremath{\Delta}E & \% & 2.33 & 22.48 & 66.28 & 35.66 & 51.16 & 20.54 & 29.46 \\
W Line tension & \% & 36.76 & 62.08 & 32.52 & 60.15 & 53.60 & 65.42 & 48.46 \\
SiO\textsubscript{2} Equilibrium volumes & Å\textsuperscript{3}/atom & 0.06 & 0.03 & 0.08 & 0.11 & 0.02 & 0.027 & 0.188 \\
SiO\textsubscript{2} Relative energies & meV/atom & 1.40 & 1.79 & 2.77 & 5.35 & 0.25 & 3.32 & 4.53 \\
SiO\textsubscript{2} Bulk moduli & GPa & 4.92 & 2.81 & 2.94 & 4.08 & 1.96 & 3.25 & 3.57 \\
SiO\textsubscript{2} Quartz--coesite & GPa & 0.63 & 0.14 & 0.74 & 1.27 & 0.18 & 0.222 & 0.182 \\
SiO\textsubscript{2} Coesite--stishovite & GPa & 0.11 & 0.15 & 0.26 & 0.11 & 0.06 & 0.356 & 0.150 \\
SiO\textsubscript{2} Quartz \ensuremath{\alpha}--\ensuremath{\beta} $T_{\mathrm{c}}$ & K & 59.40 & 73.70 & 16.65 & 103.35 & 76.60 & 40.80 & 57.05 \\
\end{longtable}
\endgroup

\begingroup
\small\setlength{\tabcolsep}{3pt}\renewcommand{\arraystretch}{1.17}
\setlength{\LTcapwidth}{\textwidth}
\begin{longtable}{@{}
  >{\raggedright\arraybackslash}p{(\columnwidth - 14\tabcolsep) * \real{0.2879}}
  >{\raggedright\arraybackslash}p{(\columnwidth - 14\tabcolsep) * \real{0.1017}}
  >{\raggedright\arraybackslash}p{(\columnwidth - 14\tabcolsep) * \real{0.1017}}
  >{\raggedright\arraybackslash}p{(\columnwidth - 14\tabcolsep) * \real{0.1017}}
  >{\raggedright\arraybackslash}p{(\columnwidth - 14\tabcolsep) * \real{0.1017}}
  >{\raggedright\arraybackslash}p{(\columnwidth - 14\tabcolsep) * \real{0.1017}}
  >{\raggedright\arraybackslash}p{(\columnwidth - 14\tabcolsep) * \real{0.1017}}
  >{\raggedright\arraybackslash}p{(\columnwidth - 14\tabcolsep) * \real{0.1017}}@{}}
\caption[\textbf{Numbers of valid evaluated settings}]{\textbf{Numbers of valid evaluated settings}}\label{tab:S12}\\
\toprule
\textbf{Evaluation} & \textbf{\ensuremath{\Delta}} & \textbf{Full} & \textbf{Half} & \textbf{Head} & \textbf{Replay} & \textbf{L2-SP\newline{} small} & \textbf{L2-SP\newline{} large} \\
\midrule
\endfirsthead
\toprule
\textbf{Evaluation} & \textbf{\ensuremath{\Delta}} & \textbf{Full} & \textbf{Half} & \textbf{Head} & \textbf{Replay} & \textbf{L2-SP\newline{} small} & \textbf{L2-SP\newline{} large} \\
\midrule
\endhead
\midrule
\endfoot
\bottomrule
\endlastfoot
Water NPT completion & 1/1 & 1/3 & 0/2 & 1/3 & 3/3 & 0/4 & 0/2 \\
Water diffusion evaluated & 1 & 1 & 0 & 1 & 3 & 0 & 0 \\
W Peierls barrier & 1/1 & 2/2 & 2/2 & 0/2 & 2/2 & 2/2 & 2/2 \\
SiO\textsubscript{2} EOS & 1/1 & 2/2 & 1/2 & 1/2 & 2/2 & 2/2 & 2/2 \\
SiO\textsubscript{2} phase boundaries & 1/1 & 2/2 & 2/2 & 2/2 & 2/2 & 2/2 & 2/2 \\
Quartz \ensuremath{\alpha}--\ensuremath{\beta} evaluated & 1/1 & 2/2 & 2/2 & 2/2 & 2/2 & 2/2 & 2/2 \\
\end{longtable}
\endgroup

Silica polymorph ordering is evaluated separately from the relative-energy MAE. Using the lowest sampled energy of each of the five phases in Figure 6 (not extrapolated EOS minima), the SCAN order is \ensuremath{\alpha}-quartz \textless{} \ensuremath{\alpha}-cristobalite \textless{} tridymite \textless{} coesite \textless{} stishovite. The numbers matching this complete order are \ensuremath{\Delta} 1/1, Full 2/2, Half 1/2, Head 0/2, Replay 2/2, L2-SP small 2/2 and L2-SP large 1/2. A wrong order is a qualitative failure (\ensuremath{\times}); mixed outcomes are \ensuremath{\circ}/\ensuremath{\times}. Head at \ensuremath{\eta} = 10\textsuperscript{\ensuremath{-}3} places coesite below \ensuremath{\alpha}-cristobalite and tridymite; Head at \ensuremath{\eta} = 10\textsuperscript{\ensuremath{-}2} places \ensuremath{\alpha}-cristobalite below \ensuremath{\alpha}-quartz. Half at \ensuremath{\eta} = 10\textsuperscript{\ensuremath{-}3} and L2-SP at \ensuremath{\eta} = 10\textsuperscript{\ensuremath{-}3}, \ensuremath{\lambda} = 3\ensuremath{\times}10\textsuperscript{\ensuremath{-}5} also place coesite below \ensuremath{\alpha}-cristobalite and tridymite; Half additionally exhibits the compressed-stishovite anomaly. Base places \ensuremath{\alpha}-cristobalite and tridymite below \ensuremath{\alpha}-quartz. The \ensuremath{\Delta}-model matches the sampled order, but its tridymite--coesite separation is only approximately 0.024 meV/atom, so this near-degeneracy does not establish a robust ordering of fitted equilibrium minima. This sampled-order assessment includes settings excluded from quantitative EOS averages and must not be interpreted as an additional count of valid EOS fits.

For silica phase boundaries, Table~\ref{tab:S11} reports temperature-averaged absolute errors: absolute pressure deviations are averaged over the reference temperatures specified in Table~\ref{tab:S9} and then equally over settings. These MAEs differ from the signed method means in Figure 7b,c. For quartz $T_{\mathrm{c}}$, errors are mean $\lvert T_{\mathrm{c}}-846\,\mathrm{K}\rvert$ over all evaluated settings, calculated before rounding; both settings are included for Full and Replay. Tables 2, S11 and S12 separate L2-SP small and large consistently with the figures. Each group contains two settings for tungsten and silica; water has four small-\ensuremath{\lambda} settings and two large-\ensuremath{\lambda} settings. Replay has a mean $T_{\mathrm{c}}$ error of 76.60 K and therefore exceeds the \ensuremath{\leq}75 K criterion in Table 2; both Replay settings completed the calculation.

For W hard--easy core \ensuremath{\Delta}E, Table~\ref{tab:S11} uses the cylinder results in Table~\ref{tab:S7} and a DFT reference of 129 meV/b. For each strategy, the reported error is the mean of $\lvert \Delta E_{\mathrm{h-e}} - 129\rvert/129 \times 100\%$ over all its evaluated settings, including Head. The numbers evaluated are 1, 2, 2, 2, 2, 2 and 2 for \ensuremath{\Delta}, Full, Half, Head, Replay, L2-SP small and L2-SP large, respectively. The numbers individually meeting the \ensuremath{\leq}10\% criterion are 1/1, 0/2, 0/2, 0/2, 0/2, 1/2 and 0/2. Only \ensuremath{\Delta} meets this criterion on the strategy-level mean. The qualifying L2-SP setting is \ensuremath{\eta} = 10\textsuperscript{\ensuremath{-}3}, \ensuremath{\lambda} = 10\textsuperscript{\ensuremath{-}5} (130 meV/b); it belongs to L2-SP small, whose mean error is 20.54\%; the large-group mean error is 29.46\%. Quadrupole values are used only for geometry validation and do not enter this summary.

For W reference intervals, error is the distance to the nearest interval boundary, zero inside, divided by the interval midpoint for percentage errors. The Peierls row uses the unnormalized mean distance outside 70--105 meV/b; L2-SP small has a mean outside-interval error of 3.55 meV/b, whereas both large-\ensuremath{\lambda} settings lie within the interval. W point-defect errors combine the vacancy, evaluated against 3.29 eV, and the three interstitial orientations, evaluated against their literature intervals. The elastic-tensor metric uses the Frobenius norm of the full 6 \ensuremath{\times} 6 Voigt matrix with C\textsubscript{11} = 522, C\textsubscript{12} = 195 and C\textsubscript{44} = 148 GPa, consistent with Figure 4.

Silica EOS averages exclude Head at 10\textsuperscript{\ensuremath{-}3} and Half at 10\textsuperscript{\ensuremath{-}3}. Quartz $T_{\mathrm{c}}$ errors use fitted central values, not their uncertainty intervals. Water density errors use the means in Table~\ref{tab:S4}; diffusion errors use uncorrected D relative to 2.41 \ensuremath{\times} 10\textsuperscript{\ensuremath{-}9} m\textsuperscript{2} s\textsuperscript{\ensuremath{-}1}. The diffusion evaluation count is not a diffusion-failure count. Rounded input values may produce small last-digit differences when summary errors are recomputed.

\renewcommand{\refname}{References cited in the Supplementary Information}
\providecommand{\bibcommenthead}{}
\renewcommand{\refname}{Supplementary References}
\bibliographystyle{sn-nature}
\bibliography{references}